\documentclass[12pt]{article}
\usepackage[english]{babel}
\usepackage[onehalfspacing]{setspace}
\usepackage[margin=1in]{geometry}
\usepackage{amsmath,amssymb,amsthm,mathtools}
\usepackage{enumitem}
\usepackage{hyperref}
\usepackage{booktabs}
\usepackage{microtype}
\usepackage[round,authoryear]{natbib}
\hypersetup{colorlinks=true,linkcolor=blue,citecolor=blue,urlcolor=blue}

\usepackage{tikz}
\usetikzlibrary{arrows.meta}

\tikzset{
  PS diagram/.style={font=\small,color=black,text=black,line cap=round,line join=round},
  PS line/.style={draw=black,line width=.55pt},
  PS solid/.style={draw=black,line width=1.25pt},
  PS dashed/.style={draw=black,line width=1.15pt,dash pattern=on 4.8pt off 3pt},
  PS arrow/.style={-{Latex[length=7pt,width=5pt]},shorten >=3pt}
}

\usepackage{subcaption}
\usepackage{xcolor}
\usetikzlibrary{arrows.meta}
\newcommand{\Xomit}[1]{}

\newcommand{\spn}{\operatorname{span}}

\newcommand{\intr}{\operatorname{int}}
\newcommand{\HH}{\mathcal H}
\newcommand{\E}{\mathcal E}
\newcommand{\R}{\mathbb R}
\newcommand{\Z}{\mathbb Z}
\newcommand{\conv}{\operatorname{conv}}

\newcommand{\dom}{\operatorname{dom}}
\newcommand{\argmax}{\operatorname*{arg\,max}}

\newcommand{\aff}{\operatorname{aff}}

\newcommand{\relint}{\operatorname{relint}}
\newcommand{\verts}{\operatorname{vert}}

\newcommand{\cone}{\operatorname{cone}}
\newcommand{\spanR}{\operatorname{span}_{\R}}
\newcommand{\spanZ}{\operatorname{span}_{\Z}}
\newcommand{\Om}{\Omega}
\newcommand{\topic}[1]{\par\smallskip\noindent\textit{#1.}\enspace}

\newcommand{\DC}{\mathrm{DC}_{\Omega^{\flat}}}
\newcommand{\SI}{\mathrm{SI}_{\Omega^{\flat}}}
\newcommand{\GS}{\mathrm{GS}_{\Omega^{\flat}}}

\newcommand{\BK}{\mathrm{BK}_{\Omega^{\flat}}}
\theoremstyle{definition}
\newtheorem{definition}{Definition}
\newtheorem{example}{Example}

\theoremstyle{plain}
\newtheorem{lemma}{Lemma}
\newtheorem{proposition}{Proposition}
\newtheorem{theorem}{Theorem}
\newtheorem{corollary}{Corollary}
\newtheorem{remark}{Remark}
\title{{\large On General \(\Omega^{\flat}\)-Discrete Concave Utility Functions}\footnote{The first author is supported by the National Natural Science Foundation of China (NSFC No. 72573097). 
He also wishes to thank the Centre for Institution and Mechanism of the University of Macau for its financial support and hospitality.
The second author is supported by 2025-2026 CPG and UMDF grants of the University of Macau and 2016-2025 RIS grants of DERS of the University of York. This
paper was presented at the University of Macau workshop on Markets, Institutions, and Policies, 10th November 2026.
We thank participants for their helpful comments.}} 

\author{  \\  Xu Lang\thanks{Center for Economic Research, Shandong University, Jinan, China. Email: {\it langxu1011@gmail.com}} \,\ and \,\, Zaifu Yang\thanks{Department of Economics, University of Macau, Macau. Email: {\it zaifuyang@um.edu.mo}}}
\date{December 2026}
\date{ }
\begin{document}
\maketitle

\begin{center}
This version: December 2026
\end{center}

\noindent \textbf{Abstract:}  We introduce discrete concave utility functions on finite integer domains through a single exchange condition associated with a unimodular exchange system. This general framework accommodates a wide variety of indivisible commodities and characterizes universal gross substitutes, universal single improvement, and unimodular demand types. We establish closure under aggregation and linear perturbations, characterize maximal classes, and derive surplus and welfare bounds. Separation results yield competitive equilibrium with integer prices and support every efficient allocation. A converse identifies conditions under which universal integer-price equilibrium requires this utility structure. The results provide a utility-based framework for analyzing equilibrium, welfare, and market design with indivisibilities.

\vspace{0.2cm}


\vspace{0.2cm}


\newpage

\section{Introduction}
 
Utility functions are primitives of microeconomic analysis and equilibrium theory, from which demand, indirect utility, consumer surplus, and welfare gains and losses are derived; see, e.g. \cite{Debreu1959,MWG1995,JehleReny2011}. Convexity and concavity underpin standard results on efficiency and equilibrium existence in economies with divisible goods. However, many goods are inherently indivisible or traded in discrete quantities, so feasible bundles lie on an integer lattice, creating
a substantial departure from convexity. Suitable utility conditions must therefore capture both economic preferences and the integer structure of consumption.

Much of the literature addresses indivisibility through conditions on demand responses to price changes or the geometry of optimal bundles. A natural and complementary approach imposes conditions directly on utility values and derives demand properties, aggregation, and equilibrium from them. 
This allows preferences to be specified explicitly, connects market behavior to underlying bundle values, and provides a direct framework for analyzing surplus and welfare.

This paper develops a general class of utility functions for this purpose. The commodity space is the integer lattice $\mathbb Z^n$, and each utility function has a finite, nonempty effective domain. A value of $-\infty$ represents an infeasible or unacceptable bundle, allowing preference restrictions and quantity constraints to be incorporated into the same formulation. The definition combines a unimodular exchange system $\Omega$, whose vectors describe elementary bundle adjustments, with an inequality comparing the utilities of two bundles before and after a bilateral exchange. Unlike formulations confined to the binary domain $\{0,1\}^n$, the framework accommodates multiple units of heterogeneous indivisible goods.

The exchange inequality has a direct economic interpretation. For any two distinct feasible bundles $x$ and $y$, an admissible adjustment $d\in\Omega$ can be transferred from $x$ to $y$ without reducing their combined utility: $u(y+d)-u(y)\geq u(x)-u(x-d).$
The utility gained by adding the adjustment to $y$ is at least as large as the utility lost by removing it from $x$. When the difference between the bundles lies along an elementary direction, the definition requires the corresponding primitive step. In this case, the inequality exhibits diminishing marginal utility along that direction. 
More generally, elementary adjustments can involve several goods simultaneously, accommodating a wide variety of indivisible commodities through the structure of \(\Omega\).

Our first contribution is to establish the basic concavity and demand properties implied by this primitive exchange condition. Effective domains and demand sets are hole free: they contain every integer point in their convex hulls. Utilities admit concave extensions, and the edges of demand polytopes follow directions in the prescribed unimodular exchange system. These conclusions connect comparisons of utility values to the geometry of feasible and optimal bundles. We also establish equivalent characterizations through universal gross substitutes, universal single improvement, and unimodular demand types. These equivalences explain how the same underlying restriction can be expressed through bundle values, responses to price changes, local surplus improvements, or demand geometry.

These characterizations also yield quantitative implications for individual welfare. We examine how an elementary adjustment affects surplus when the price of one good changes and relate the resulting gain to changes in indirect utility. For a bundle that is not demanded, universal single improvement guarantees an elementary adjustment recovering at least a specified fraction of the gap between its surplus and maximum attainable surplus. The framework therefore provides information beyond the existence of an improving move: it connects local adjustments to the magnitude of the agent's remaining surplus gap.

Our second contribution concerns aggregation. We prove that utilities associated with a common unimodular exchange system are closed under max convolution, which represents the maximum total utility obtainable by allocating an aggregate bundle among agents. Consequently, aggregation preserves the same form of discrete concavity. We further characterize maximal classes of discrete concave functions closed under both max convolution and linear perturbations through maximal unimodular exchange systems. These results explain why the exchange structure is suitable for market analysis: the restrictions imposed on individual utilities survive the formation of aggregate utility and the subtraction of expenditure at given prices.

Our third contribution develops separation results and applies them to competitive equilibrium. A price-separation lemma identifies an elementary direction separating the supporting-price sets of two distinct supported bundles. Under additional integrality and concavity conditions, the separating constant can be chosen to be an integer. We also establish an affine separation result for integer-valued discrete concave and discrete convex functions associated with a common unimodular exchange system. These tools yield competitive equilibrium with integer prices whenever agents have integer-valued utilities in the class and aggregate supply is feasible. Conversely, under the stated closure and convexified-feasibility conditions, universal equilibrium existence with integer prices requires integer-valued utilities sharing a common unimodular exchange system.

Finally, we provide explicit quadratic and separable utility constructions based on elementary exchange coordinates and diminishing marginal increments. These specifications make assumptions about bundle values explicit and support applications linking demand, aggregation, welfare, and equilibrium with integer prices.

{\bf Related literature:}  This paper relates to several strands of the literature on equilibrium, matching, and auction design. The seminal paper of \cite{KelsoCrawford1982} established gross substitutes as a benchmark sufficient condition for competitive equilibrium in markets with indivisibilities. Their job-matching model permits firms to hire multiple heterogeneous workers through salary adjustments, extending \cite{KB1957,SS1971,CrawfordKnoer1981}. \cite{GulStacchetti1999} developed the equilibrium theory further, established equivalent conditions including single improvement, and proved a maximal-domain result for preference classes containing unit demand.

\cite{SunYang2006} incorporated complementarity, establishing equilibrium with substitutes within two groups of goods and complements across them.
 Subsequent work developed adjustment processes, auctions, and preference extensions; see \cite{SunYang2009,SunYang2014,Teytelboym2014,ShiouraYang2015}. Related advances in matching and trading networks include \cite{HatfieldMilgrom2005,HKMOW2013,HKMOW2019}.

A particularly important general approach is developed by \cite{BaldwinKlemperer2019} through demand types $\Omega$, which describe the possible directions of demand changes. Combined with hole-freeness and concave extensibility of the underlying utility functions, unimodularity characterizes demand types that guarantee competitive equilibrium for all valuations satisfying these conditions and all relevant supplies. Their analysis also reveals a richer range of equilibrium-compatible complementarities than substitutabilities. Our approach complements this geometric perspective by expressing the three requirements through a single exchange condition directly on utility values. This primitive formulation facilitates the construction of utility functions and provides an explicit basis for calculating surplus and welfare gains and losses, linking bundle valuations to demand behavior and equilibrium.

The \(M^\natural\)-concave functions of \cite{MurotaShioura1999,Murota2003} provide a direct utility formulation of gross substitutes, as established on the binary domain by \cite{FujishigeYang2003}. Equilibrium models allowing income effects include earlier unit-demand settings studied in \cite{Quinzii1984,Gale1984,KanekoYamamoto1986,LTY1997,Yang2000} and broader analyses in \cite{DanilovKoshevoyMurota2001,FujishigeYang2002,BJKT2023,NV2024}. Related work by \cite{GPZ2024} studies efficient allocation through constrained pseudomarkets with stochastic consumption.

Related approaches connect equilibrium with optimization and supporting prices \cite{BikhchandaniMamer1997}
and \cite{Ma1998}. This paper is also closely related to the dynamic auctions developed by  \cite{DGS1986,GulStacchetti2000,Milgrom2000,Ausubel2006,MilgromStrulovici2009,SunYang2009,SunYang2014,ShiouraYang2015,FujishigeYang2026}. Closest to our formulation is the binary-domain analysis of \cite{LangYang2026}, which we extend to general integer bundles, linking utility specification, demand, aggregation, separation, and welfare.

This paper is organized as follows. Section 2 introduces \(\Omega^\flat\)-discrete concave utility functions. Section 3 develops their basic properties and equivalent demand characterizations. Section 4 establishes discrete separation, equilibrium, and welfare results. Section 5 presents explicit utility constructions, and Section 6 concludes. Proofs are collected in the appendix.

\section{$\Omega^{\flat}$-discrete concave utility functions}
\label{sec:omega}

Let $\Z^n$ denote the $n$ indivisible commodity space with the set $N=\{1,\cdots, n\}$ of good indices.
A  utility function $u:\Z^n\rightarrow\R\cup\{-\infty\}$ specifies the value $u(x)$ of each bundle $x\in \Z^n$ of goods.
The value $u(x)=-\infty$ means that bundle $x$ is infeasible or unacceptable. The effective domain of the function is denoted by 
$\dom (u)=\{x\in\Z^n \mid u(x)>-\infty\}$. 
Throughout the paper, the effective domain of each function is assumed to be nonempty and finite. We will not repeat this assumption on every occasion. 

A nonzero integer vector is primitive if the greatest common divisor of its coordinates is one. A square integer matrix is unimodular if its determinant is $+1$ or $-1$. A matrix is totally unimodular if all its minors are $0$ or $\pm1$. A unimodular basis of $\Z^n$ is a set of $n$ integer vectors that forms a basis of $\R^n$ with determinant $\pm1$.
A set $S$ is symmetric if $x\in S$ implies $-x\in S$.

\begin{definition}[Unimodular exchange system]\label{def:unimodular}
A finite set $\Omega\subseteq\Z^n\setminus\{0\}$ is a \emph{unimodular exchange system} if it
is symmetric and every linearly independent subset of $\Omega$ can be extended to a unimodular basis of $\Z^n$.
\end{definition}

 The vectors in $\Omega$ are called
\emph{elementary exchanges or adjustments}. Symmetry means that every admissible adjustment can be reversed. The basis-extension requirement is equivalent to: whenever $d^1,\ldots,d^k\in\Omega$ are linearly independent, $\sum_{j=1}^k\alpha_jd^j\in\Z^n$ implies $\alpha_j\in\Z$ for all $j$.\footnote{Unimodular systems and their properties are studied by \cite{Heller1963}.} In other words, an integer vector cannot be obtained as a genuinely fractional combination of linearly independent elementary directions. 
In particular, every vector in $\Omega$ is primitive, because a vector that belongs to a unimodular basis must itself be primitive.
See also \cite{BaldwinKlemperer2019}.

\begin{definition}[$\Omega^{\flat}$-discrete concave function]\label{def:omega-dc}
A  utility function $u:\Z^n\to \R\cup \{-\infty\}$ is called \emph{$\Omega^{\flat}$-discrete concave} if,
for every two distinct bundles $x,y\in \dom(u)$ with $x-y=kr$ where 
$k$ is a positive integer and $r$ is a primitive vector, there exists $d\in\Omega$ such that
$x-d,y+d\in \dom(u)$,
\begin{equation}\label{eq:dc}
u(x)+u(y)\le u(x-d)+u(y+d),
\end{equation}
and $d=r$ whenever $r\in\Omega$.
\end{definition}
We denote the entire condition by $\DC$ and call formula~\eqref{eq:dc} \emph{the $\Omega$-inequality}.
The condition requires that every pair of distinct feasible
bundles admits a bilateral elementary exchange that weakly
increases their combined utility. When their difference lies along
an elementary direction, the exchange must take exactly one
primitive step in that direction. Otherwise, the direction may
be any member of $\Omega$ for which feasibility and the inequality
hold. 
  
The \(\Omega\)-inequality can be written as
\[
u(y+d)-u(y)\geq u(x)-u(x-d).
\]
Thus, the utility gained by adding the adjustment \(d\) to bundle \(y\) is at least as large as the utility lost by removing it from bundle \(x\). This expresses a discrete analogue of diminishing marginal utility through feasible elementary bundle adjustments.
The interpretation is particularly direct when \(x=y+kr\) and \(r\in\Omega\), since the definition requires \(d=r\). The inequality then says that the first primitive step from \(y\) yields at least as much additional utility as the last step leading to \(x\). For other pairs of bundles, the condition requires a suitable bilateral exchange with the same gain–loss comparison, rather than diminishing marginal utility for each good separately.

We call a function $u$ \emph{$\Omega^{\flat}$-discrete convex} if $-u$ is $\Omega^{\flat}$-discrete concave.

\begin{example}
Let $B=\{(0,0),(1,0),(0,-1),(0,-2),(1,1),(1,2)\}\subseteq \Z^2$, and $\Omega=\pm\{(1,2),(0,1)\}$. The corresponding \emph{set-level exchange} axiom is the special case in which $u(z)=0$ for every $z\in B$; then the condition reduces purely to the existence of an admissible exchange vector $d$. In all panels below, the shaded quadrilateral is $\conv(B)=\conv(\{(0,-2),(1,0),(1,2),(0,0)\})$.
The red point is $x$, the blue point is $y$, and the green arrows indicate the exchange.

\bigskip
\noindent\textbf{Case 1: $r\in\Omega$ implies $d=r$.} Figure~\ref{Fig:1} illustrates this case in panels (a) and (b), where the primitive direction $r$ belongs to $\Omega$ and the exchange vector is uniquely prescribed by $d=r$. In panel (a), $x=(1,2)$, $y=(1,0)$, and $x-y=(0,2)=2(0,1)$, and the exchange moves both bundles to $(1,1)$. In panel (b), $x=(1,2)$, $y=(0,0)$, $x-y=(1,2)$, and the exchange simply swaps the two bundles. These examples illustrate that when the difference between the bundles has a direction in $\Omega$, the axiom requires an
exchange of exactly one primitive step in that direction.

\begin{figure}[h!]
\centering

\begin{minipage}{0.47\textwidth}
\centering
\textbf{(a)}\par\medskip

\begin{tikzpicture}[scale=1.15,>=Latex]
  \fill[cyan!10] (0,-2)--(1,0)--(1,2)--(0,0)--cycle;
  \draw[thick,cyan!60!black] (0,-2)--(1,0)--(1,2)--(0,0)--cycle;
  \draw[->,gray] (-0.22,0) -- (1.55,0) node[right] {$x_1$};
  \draw[->,gray] (0,-2.35) -- (0,2.35) node[above] {$x_2$};
  \draw[gray] (1,-0.06) -- (1,0.06); \node[below] at (1,0) {\small $1$};
  \foreach \y in {-2,-1,1,2} {\draw[gray] (-0.04,\y)--(0.04,\y); \node[left] at (0,\y) {\small $\y$};}
  \node[below left] at (0,0) {\small $0$};
  \foreach \p in {(0,0),(1,0),(0,-1),(0,-2),(1,1),(1,2)} \fill[black] \p circle (2.2pt);
  \fill[red] (1,2) circle (3.2pt);
  \fill[blue] (1,0) circle (3.2pt);
  \fill[green!60!black] (1,1) circle (3.2pt);
  \node[red,right] at (1,2) {$x$};
  \node[blue,right] at (1,0) {$y$};
  \draw[very thick,green!60!black,->] (1.03,1.92) -- (1.03,1.08) node[midway,right] {$d=(0,1)$};
  \draw[very thick,green!60!black,->] (1.03,0.08) -- (1.03,0.92);
\end{tikzpicture}
\end{minipage}
\hfill
\begin{minipage}{0.47\textwidth}
\centering
\textbf{(b)}\par\medskip

\begin{tikzpicture}[scale=1.15,>=Latex]
  \fill[cyan!10] (0,-2)--(1,0)--(1,2)--(0,0)--cycle;
  \draw[thick,cyan!60!black] (0,-2)--(1,0)--(1,2)--(0,0)--cycle;
  \draw[->,gray] (-0.22,0) -- (1.55,0) node[right] {$x_1$};
  \draw[->,gray] (0,-2.35) -- (0,2.35) node[above] {$x_2$};
  \draw[gray] (1,-0.06) -- (1,0.06); \node[below] at (1,0) {\small $1$};
  \foreach \y in {-2,-1,1,2} {\draw[gray] (-0.04,\y)--(0.04,\y); \node[left] at (0,\y) {\small $\y$};}
  \node[below left] at (0,0) {\small $0$};
  \foreach \p in {(0,0),(1,0),(0,-1),(0,-2),(1,1),(1,2)} \fill[black] \p circle (2.2pt);
  \fill[red] (1,2) circle (3.2pt);
  \fill[blue] (0,0) circle (3.2pt);
  \node[red,right] at (1,2) {$x$};
  \node[blue,below left] at (0,0) {$y$};
\draw[very thick,green!60!black,<->]
  (0.08,0.1) -- (0.92,1.9);
\node[green!60!black,right] at (1.10,1.25) {$d=(1,2)$};
  
\end{tikzpicture}
\end{minipage}

\caption{Two examples of Clause 1.}\label{Fig:1}
\end{figure}
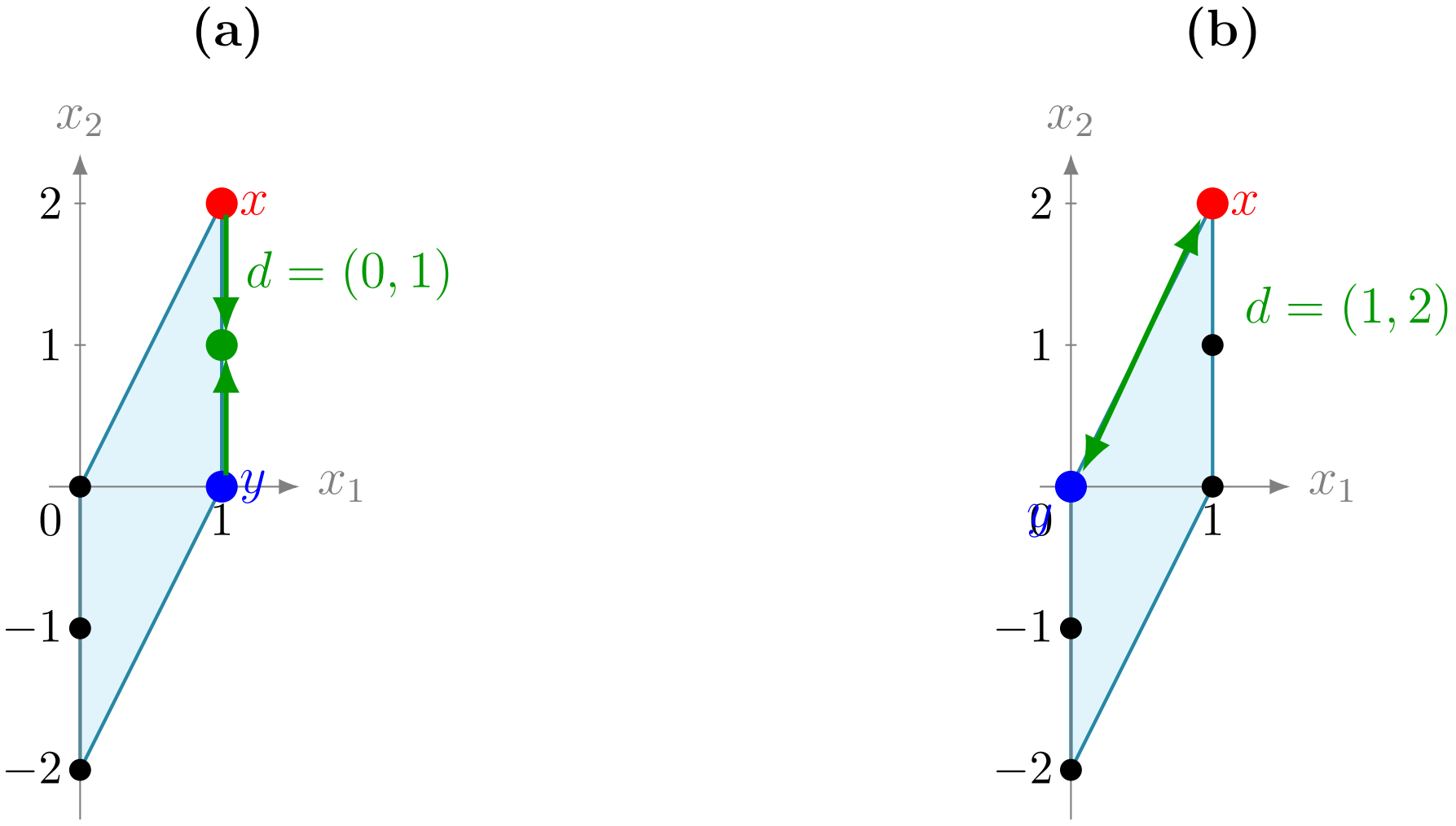

\bigskip
\noindent\textbf{Case 2: $r\notin\Omega$.}
In Figure~\ref{Fig:2}, $x=(1,0)$ and $y=(0,0)$, so the primitive
direction $r=(1,0)$ does not belong to $\Omega$.
Panel (a) uses $d=(0,-1)\in\Omega$, giving
$x-d=(1,1)$ and $y+d=(0,-1)$.
Panel (b) uses $d=(1,2)\in\Omega$, giving
$x-d=(0,-2)$ and $y+d=(1,2)$.
Both exchanges preserve feasibility and the utility sum.

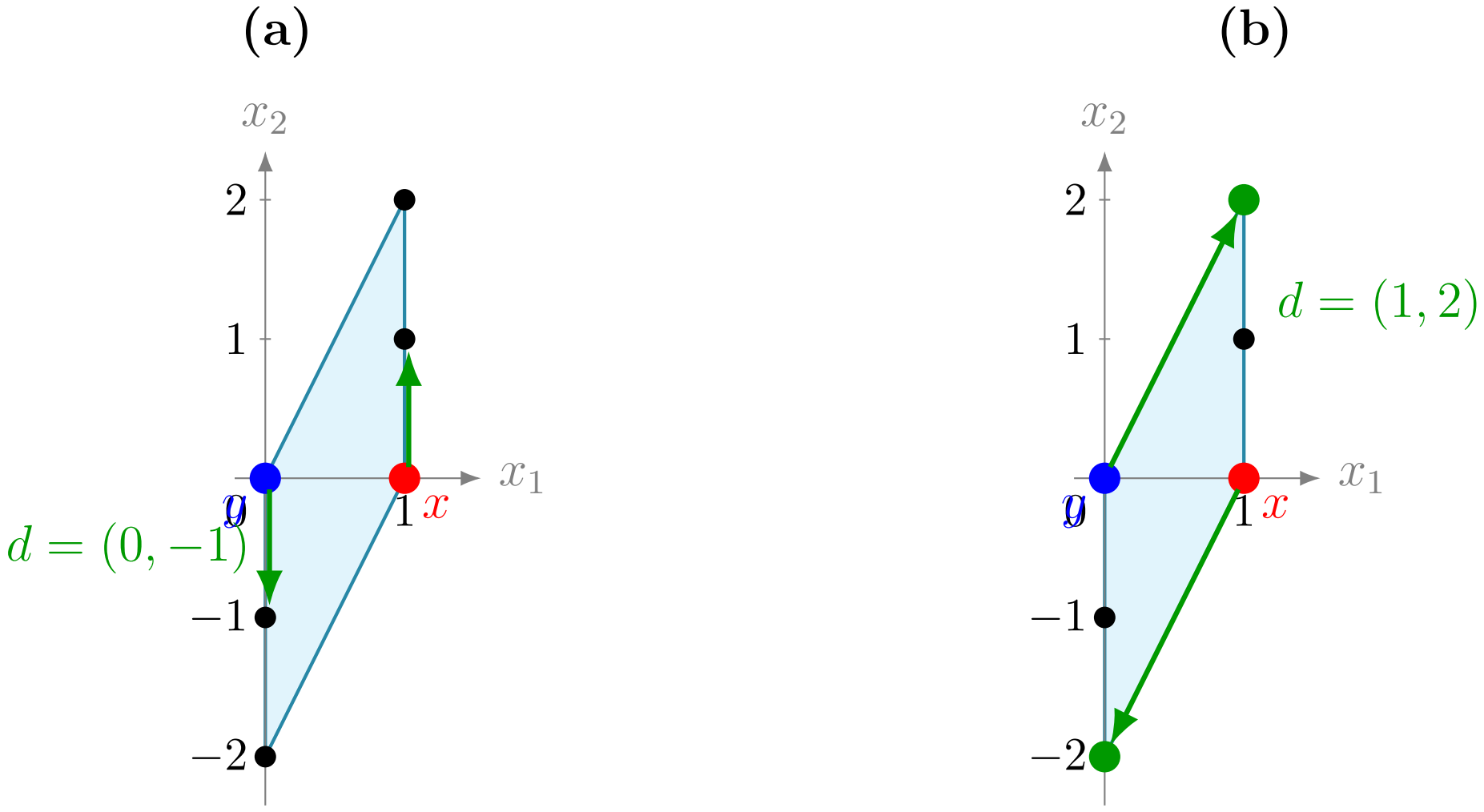
\begin{figure}[h!]
\noindent

\begin{minipage}{0.47\textwidth}
\centering
\textbf{(a)}\par\medskip

\begin{tikzpicture}[scale=1.15,>=Latex]
  \fill[cyan!10] (0,-2)--(1,0)--(1,2)--(0,0)--cycle;
  \draw[thick,cyan!60!black] (0,-2)--(1,0)--(1,2)--(0,0)--cycle;
  \draw[->,gray] (-0.22,0)--(1.55,0) node[right] {$x_1$};
  \draw[->,gray] (0,-2.35)--(0,2.35) node[above] {$x_2$};
  \draw[gray] (1,-0.06)--(1,0.06); \node[below] at (1,0) {\small $1$};
  \foreach \y in {-2,-1,1,2} {\draw[gray] (-0.04,\y)--(0.04,\y); \node[left] at (0,\y) {\small $\y$};}
  \node[below left] at (0,0) {\small $0$};
  \foreach \p in {(0,0),(1,0),(0,-1),(0,-2),(1,1),(1,2)} \fill[black] \p circle (2.2pt);
  \fill[red] (1,0) circle (3.2pt); \fill[blue] (0,0) circle (3.2pt);
  \node[red,below right] at (1,0) {$x$}; \node[blue,below left] at (0,0) {$y$};
  \draw[very thick,green!60!black,->] (0.03,-0.08)--(0.03,-0.92) node[midway,left] {$d=(0,-1)$};
  \draw[very thick,green!60!black,->] (1.03,0.08)--(1.03,0.92);
\end{tikzpicture}
\end{minipage}
\hfill
\begin{minipage}{0.47\textwidth}
\centering
\textbf{(b)}\par\medskip

\begin{tikzpicture}[scale=1.15,>=Latex]
  \fill[cyan!10] (0,-2)--(1,0)--(1,2)--(0,0)--cycle;
  \draw[thick,cyan!60!black] (0,-2)--(1,0)--(1,2)--(0,0)--cycle;
  \draw[->,gray] (-0.22,0)--(1.55,0) node[right] {$x_1$};
  \draw[->,gray] (0,-2.35)--(0,2.35) node[above] {$x_2$};
  \draw[gray] (1,-0.06)--(1,0.06); \node[below] at (1,0) {\small $1$};
  \foreach \y in {-2,-1,1,2} {\draw[gray] (-0.04,\y)--(0.04,\y); \node[left] at (0,\y) {\small $\y$};}
  \node[below left] at (0,0) {\small $0$};
  \foreach \p in {(0,0),(1,0),(0,-1),(0,-2),(1,1),(1,2)} \fill[black] \p circle (2.2pt);
  \fill[red] (1,0) circle (3.2pt); \fill[blue] (0,0) circle (3.2pt);
  \node[red,below right] at (1,0) {$x$}; \node[blue,below left] at (0,0) {$y$};
  \fill[green!60!black] (0,-2) circle (3.2pt);
  \fill[green!60!black] (1,2) circle (3.2pt);
  \draw[very thick,green!60!black,->] (0.96,-0.08)--(0.04,-1.92);
  \draw[very thick,green!60!black,->] (0.04,0.08)--(0.96,1.92);
  \node[very thick,green!60!black,right] at (1.10,1.25) {$d=(1,2)$};
\end{tikzpicture}
\end{minipage}

\caption{One example of Clause 2.}\label{Fig:2}
\end{figure}
\end{example}

\cite{LangYang2026} have recently introduced $\Omega$-discrete concave functions whose effective domains
are restricted to $\{0,1\}^n$, where $\Omega$ is a unimodular exchange system.
A function $u:\{0,1\}^n\to\R\cup\{-\infty\}$ is $\Omega$-discrete concave if for every $x,y\in \dom(u)$ and every $h$ with $x_h>y_h$,
there exists $d\in\Omega$ with $d_h>0$ and $x-d,y+d\in \dom(u)$
such that $u(x)+u(y)\le u(x-d)+u(y+d)$.

\begin{proposition}
\label{prop:omega-flat-boolean}
Let $\Omega$ be a unimodular exchange system and let
$u:\mathbb Z^n\to\mathbb R\cup\{-\infty\}$ have an effective domain
$\dom(u)\subseteq\{0,1\}^n$.
Then $u$ is $\Omega^{\flat}$-discrete concave if and only if
it is $\Omega$-discrete concave.
\end{proposition}

\section{Several Properties of $\Omega^{\flat}$-discrete concavity}

This section examines the basic properties of \(\Omega^\flat\)-discrete concave functions, including substitution and complementarity, concave extensibility, and the structure of effective domains and demand sets. It also studies surplus, indirect utility, and welfare implications, together with closure under aggregation and linear perturbations, separation of supporting prices, and equivalent demand-side characterizations.

The first proposition shows that $\Omega^{\flat}$-discrete concavity captures both substitution and complementarity.  To state the proposition, we introduce some notation. For $x,y\in\Z^n$, their coordinatewise meet and
join are denoted by $x\wedge y$ and $x\vee y$, respectively:
\[
(x\wedge y)_h=\min\{x_h,y_h\},\qquad
(x\vee y)_h=\max\{x_h,y_h\}.
\]

\begin{proposition}[Lattice substitutes and complements]
\label{prop:substitutes-complements}
Let $\Omega$ be a unimodular exchange system and let $u$ be
$\Omega^{\flat}$-discrete concave with effective domain $B$.
Fix distinct $h,l\in N$ and
$x,y\in B$ with $x-y=e(h)-e(l)$ and
$x\wedge y,x\vee y\in B$.
\begin{enumerate}[label=\arabic*.]
\item \textnormal{[Complements]} If $e(h)+e(l)\in\Omega$, then
\[
u(x)+u(y)\le u(x\wedge y)+u(x\vee y).
\]
\item \textnormal{[Substitutes]} If $e(h)-e(l)\in\Omega$, then
\[
u(x)+u(y)\ge u(x\wedge y)+u(x\vee y).
\]
\end{enumerate}
\end{proposition}

A price vector $p=(p_1,\cdots, p_n)\in \R^n$ specifies a price $p_h$ for each good $h\in N$.
 Given prices $p$, a utility function $u$, and a bundle $x\in \dom(u)$, define the set of demands,  the indirect utility,
 and the surplus by
 \[
D_u(p)=\argmax_{x\in \dom(u)} \{u(x)-p\cdot x\}, \,\,V_u(p)=\max_{x\in \dom(u)} \{u(x)-p\cdot x\},\,\,
\mbox{and}\,\, v_p(x)=u(x)-p\cdot x.
  \]
 Because $\dom(u)$ is nonempty and finite, the demand set is nonempty. Note that each agent has
 quasilinear utilities in money.

Given a set $S$ in $\R^n$, let $\conv (S)$ denote the convex hull of $S$.
If $S$ is a finite set, then $\conv(S)$ is a polytope-a convex hull of
a finite number of vectors in $S$. The extreme points
of the polytope are called \emph{vertices.}  A one-dimensional face of a polytope is \emph{an edge} of the polytope.
The convex hull $\conv(D_u(p))$ of a demand set $D_u(p)$ is called \emph{the demand polytope} under utility function $u$
at prices $p$.
A set $S\subseteq \Z^n$ is \emph{hole free} or \emph{discrete convex} if $S=\conv(S)\cap \Z^n$. 

A function $u:\Z^n\to \R\cup \{-\infty\}$ is \emph{discrete concave} if for any $x^1,\cdots, x^t\in \Z^n$ and any $\lambda_1\ge 0, \cdots, \lambda_t\ge 0$ with
$\sum_{j=1}^t\lambda_j x^j\in \Z^n$ and $\sum_{j=1}^t \lambda_j=1$, it satisfies $u(\sum_{j=1}^t\lambda_j x^j)\ge \sum_{j=1}^t\lambda_j u(x^j)$.
If $u$ is discrete concave, clearly the function $u_p$ defined by $u_p(x)=u(x)-p\cdot x$ for any $p\in \R^n$ is also discrete concave.
We call $u_p$ a \emph{linear perturbation} of $u$.

\begin{proposition}[Discrete concavity]
\label{prop:dis-con}
Let $\Omega$ be a unimodular exchange system and let $u$ be
$\Omega^{\flat}$-discrete concave.
Then $u$ is discrete concave.
\end{proposition}

A function $u:\Z^n\to \R\cup \{-\infty\}$ with a finite nonempty domain is \emph{concave extensible} if
there exists a concave function  ${\widetilde u}:\conv(\dom(u))\to \R$ such that  $u(x)={\widetilde u}(x)$ for any $x\in \dom(u)$. 
Given a function $u:S\to \R\cup \{-\infty\}$ with  $S\subset \Z^n$, we can extend it to the entire lattice $\Z^n$
by setting its value to $-\infty$ outside $\dom(u)$ and define its \emph{concave closure} by
\begin{equation}\label{eq:envelope}
\widetilde u(x)=\inf_{p\in\R^n,\ \alpha\in\R}
\left\{p\cdot x+\alpha\;\middle|\;
 p\cdot y+\alpha\ge u(y)\quad\text{for every }y\in\Z^n\right\}.
\end{equation}
The function $\widetilde u$ is the pointwise infimum of the affine functions on $\R^n$
and is therefore concave \citep[Theorem~5.5]{Rockafellar1970}. 
We use a function's concave closure to obtain its concave extensibility.

\begin{proposition}\label{prop:basic-properties}
Let $\Omega$ be a unimodular exchange system and let $u$ be $\Omega^{\flat}$-discrete concave. Then
\begin{enumerate}[label={\rm (\roman*)}]
\item $\dom(u)$ is hole free;
\item $u$ is concave extensible;
\item for every $p\in\R^n$, each edge of the demand polytope $\conv(D_u(p))$ is parallel to a vector in $\Omega$ and $D_u(p)$ is hole free.
\end{enumerate}
\end{proposition}

For two functions  $u$ and $v$, define their \emph{max convolution} by
\begin{equation}\label{eq:convolution}
(u\oplus v)(z)=\max_{a+b=z}\{u(a)+v(b)\},
\end{equation}
where the maximum of the empty set is $-\infty$.
A class $\mathcal G$  of discrete concave functions is  \emph{closed under max convolution} if $u\oplus v\in \cal G$ for any
 $u,v\in\mathcal G$. It is well known that the standard discrete concave functions need not satisfy max convolution closure. To see this, let $f(x)=-x_1^2$ and $g(x)=-(x_1-2x_2)^2$ be restrictions of concave functions on $\mathbb R^2$ to the common effective domain
$\{0,1,2\}^2$. Their max convolution $h=f\oplus g$ is not discrete concave. Indeed, direct calculation gives $h(0,0)=0$, $h(1,1)=-1$, and $h(2,2)=0$, with the maxima attained respectively at decompositions $(0,0)+(0,0)$, $(0,0)+(1,1)$, and $(0,1)+(2,1)$. Since $(1,1)=\frac12(0,0)+\frac12(2,2)$, concavity would require
$h(1,1)\geq \frac12h(0,0)+\frac12h(2,2)=0$, contradicting $h(1,1)=-1$. 

The next result shows that the set of all $\Omega^{\flat}$-discrete concave functions for each unimodular exchange system $\Omega$ is closed under max convolution.
\begin{theorem}[Closure under max convolution]\label{thm:closure}
If $u$ and $v$ are $\Omega^{\flat}$-discrete concave for the same unimodular exchange system $\Omega$, then $u\oplus v$ is $\Omega^{\flat}$-discrete concave. 
\end{theorem}
Consequently, every finite max convolution of such utilities is $\Omega^{\flat}$-discrete concave.
We will further strengthen this theorem in the following.

Given a utility function $u$, for $x\in \dom(u)$, define its set of supporting price vectors by
 \[
 C_x=\{p\in \R^n\mid x\in D_u(p)\}.
 \]
 Let $E(u)$ be the symmetric set of primitive integer vectors in $\Z^n$ that contains all edge directions of every demand polytope $\conv(D_u(p))$ as $p\in \R^n$ varies.
 We call $p\cdot d$ \emph{the cost of a net trade} at prices $p$ and an elementary adjustment $d$ in a unimodular exchange system
 $\Omega$. The following lemma shows that for any distinct bundles $x$ and $y$ that each admit a supporting price vector, there exists an elementary
 adjustment $d$ observed in demand whose highest cost in those price vectors supporting $x$ is no more than the lowest cost in those  price vectors
 supporting $y$. So, it gives a separation result. This lemma  will play an important role in proving several results.
 
 \begin{lemma}[Price separation Lemma]\label{lem:price-separation}
Assume that $E(u)$ is contained in a unimodular exchange system $\Omega$. For any different bundles $x,y\in \dom(u)$ with $C_x\ne \emptyset$
and $C_y\ne \emptyset$, there exist $d\in E(u)$ and $\alpha\in\R$ such that
\begin{equation}
\label{eq:sep}
\begin{aligned}
 p\cdot d &\le \alpha
 &&\text{for all } p\in C_x,\\
 q\cdot d &\ge \alpha
 &&\text{for all } q\in C_y.
\end{aligned}
\end{equation}
\end{lemma}

The lemma requires only that \(E(u)\subseteq\Omega\), with no further restrictions on \(u\). Under additional conditions on \(u\), the separating constant can be chosen to be an integer, as stated in the following corollary.

\begin{corollary}\label{cor:integer}
Suppose \(u\) is integer-valued on its finite, nonempty, hole-free effective domain, is concave extensible, and satisfies
\(E(u)\subseteq\Omega\) for a unimodular exchange system \(\Omega\).
For any distinct \(x,y\in \dom(u)\) with \(C_x\ne\varnothing\) and \(C_y\ne\varnothing\), there exist \(d\in E(u)\) and \(\alpha\in\Z\) such that
\begin{equation}\label{integersep}
\begin{aligned}
 p\cdot d &\le \alpha
 &&\text{for all } p\in C_x,\\
 q\cdot d &\ge \alpha
 &&\text{for all } q\in C_y.
\end{aligned}
\end{equation}
\end{corollary}

 A class  $\mathcal G$ of functions
is \emph{closed under linear perturbations} if for any
$u\in\mathcal G$ and any $p\in\R^n$, the linear perturbation function
$u_p$ belongs to $\mathcal G$. A class $\mathcal G$ of discrete concave functions closed
under both max convolution and linear perturbations is
\emph{maximal} if it is not properly contained in any
other class of discrete concave functions closed under
both operations. We say a unimodular exchange system $\Omega$ is \emph{maximal}
if it is not properly contained in any other unimodular
exchange system in $\Z^n$.

\begin{theorem}\label{thm:maximality}A class $\mathcal G$ is a maximal set of discrete concave functions closed
under both max convolution and linear perturbations  if and only if $\mathcal G$ is the class of all $\Omega^{\flat}$-discrete concave functions for a unique maximal unimodular exchange system $\Omega$.
\end{theorem}

The following condition extends the benchmark gross substitutes (GS) condition of \cite{KelsoCrawford1982} from the binary domain \(\{0,1\}^n\) to the general integer lattice \(\mathbb{Z}^n\), accommodating a broad range of indivisible commodities.

\begin{definition}[Universal GS ($\GS$)]\label{def:gs} A utility $u:\Z^n\to\R\cup\{-\infty\}$ with a finite nonempty effective domain  satisfies
Property $\GS$  if, for every $p\in\R^n$,
$h\in N$, and $x\in D_u(p)$, either
$x\in D_u(p+te(h))$  for all $t\ge0$,
or, letting $\tau=\max\{t\ge0\mid x\in D_u(p+te(h))\}$ and $q=p+\tau e(h)$, the following hold:
\begin{enumerate}[label={\rm (\roman*)}]
\item there is $r\in\Omega$ with $r_h>0$ and $x-r\in D_u(q)$;
\item for every $y\in D_u(q)$, if $x-y=kr$ for some $k\in\Z_{++}$ and $r\in\Omega$ with $r_h>0$, then $x-r\in D_u(q)$.
\end{enumerate}
\end{definition}

The definition describes how an agent can adjust a demanded bundle when the price of one good \(h\) rises while all other prices remain fixed. Either the original bundle remains optimal throughout, or, at the last price at which it is optimal, the agent is indifferent between keeping it and making an elementary adjustment \(x\mapsto x-r\) that reduces consumption of \(h\). The other components of \(r\) specify which goods are acquired or relinquished together with this reduction, allowing both substitution and complementarity. Moreover, if a farther bundle \(x-kr\) is demanded at that price, the first step \(x-r\) must also be demanded, ensuring that an optimal adjustment is available without skipping the first elementary step. A similar property to condition (i) here is discussed in \citet[proof of Theorem 5.11, p.69]{BaldwinKlemperer2014}.

UGS admits an equivalent formulation for price decreases.
When the original bundle ceases to be demanded, the agent can
make an elementary adjustment at the last price at which it
remains demanded, reducing consumption of good $h$ if its price
rises and increasing consumption if its price falls. See \cite{Varian1985} for the case of divisible
goods. The following proposition covers both price increases and
price decreases. It decomposes the change in surplus achieved
through a single elementary adjustment into the direct price
effect on the original bundle and the additional gain from
the adjustment. This decomposition provides a lower bound
on the change in indirect utility.

Let $\operatorname{sgn}$ denote \emph{the sign function}, where
$\operatorname{sgn}(\delta)$ equals $1$, $0$, or $-1$
according as $\delta>0$, $\delta=0$, or $\delta<0$,
respectively.

\begin{proposition}[Welfare implication of UGS]
\label{prop:lec-gs-welfare}
Suppose $u$ satisfies UGS.
Let $x\in D_u(p)$ and $p'=p+\delta e(h)$, where $\delta\in\R$.
If $x\in D_u(p')$, then
$V_u(p')-V_u(p)=-\delta x_h$.
Otherwise, let $s=\operatorname{sgn}(\delta)$ and $\tau=\max\{t\ge0\mid x\in D_u(p+st e(h))\}$, $q=p+s\tau e(h)$.
Then $0\le\tau<|\delta|$, and some $d\in\Omega$ satisfies
$d_h>0$, $x-sd\in D_u(q)$, and
$ v_{p'}(x-sd)-v_p(x)
 =-\delta x_h+(|\delta|-\tau)d_h$.
\end{proposition}

The following condition extends  the single improvement (SI) property of \cite{GulStacchetti1999} from \(\{0,1\}^n\) to the general integer lattice \(\Z^n\) to accommodate a wide variety of indivisible commodities. \cite{GulStacchetti1999} established the equivalence of SI and GS, while \cite{FujishigeYang2003} showed that GS is equivalent to the \(M^{\natural}\)-concavity of \cite{MurotaShioura1999,Murota2003}.

\begin{definition}[Universal SI ($\SI$)]\label{def:si} A utility $u:\Z^n\to\R\cup\{-\infty\}$ with a finite nonempty effective domain  satisfies
Property $\SI$ if, for every $p\in\R^n$ and $x,y\in \dom(u)$ with $v_p(y)>v_p(x)$,
\begin{enumerate}[label={\rm (\roman*)}]
\item there exists $d\in\Omega$ with $x+d\in \dom(u)$ and $v_p(x+d)>v_p(x)$;
\item for every $r\in\Omega$ and $k\in\Z_{++}$, $y-x=kr$ implies $x+r\in \dom(u)$ and $v_p(x+r)>v_p(x)$.
\end{enumerate}
\end{definition}

The first clause requires an elementary improvement from $x$: whenever
$y$ has strictly higher surplus than $x$, there is an elementary
adjustment $d\in\Omega$ that moves $x$ to another feasible bundle with
strictly higher surplus. The second clause strengthens this requirement along an elementary adjustment direction. If the better bundle $y$ is obtained from $x$ along an elementary direction, then the first step $x+r$ must already be
feasible and strictly better than $x$. 
Thus, whenever moving several steps along an elementary direction raises surplus, moving just one step in that direction must already be feasible and raise surplus.
Note that Condition (i) here is introduced by  \citet[Definition 5.2]{BaldwinKlemperer2014} as the complete $\Omega$-improvement property.\footnote{In their characterization, \citet[Corollary~5.5 and
Theorem~5.11]{BaldwinKlemperer2014} have imposed this condition together with hole-freeness and concave extensibility (see Definition~\ref{def:concave-demand-type} below). In our characterization, clause~(ii) takes the place of these two additional assumptions.}

Universal single improvement ensures that a suitable elementary adjustment recovers at least a fixed fraction of the gap between current and maximum surplus, while its gain cannot exceed that gap.

\begin{proposition}[Welfare implication of USI]
\label{prop:lec-si-welfare}
Suppose $u$ satisfies USI with a finite nonempty effective domain.
For every $p\in\mathbb R^n$ and $x\in \dom(u)\setminus D_u(p)$,
some $d\in\Omega$ satisfies $x+d\in \dom(u)$ and $0<
\frac{V_u(p)-v_p(x)}{n(|\dom(u)|-1)}
\le v_p(x+d)-v_p(x)
\le V_u(p)-v_p(x)$.
\end{proposition}

A suitable elementary adjustment recovers at least a fraction
$1/(n(|\dom(u)|-1))$ of this surplus gap, with this fraction depending only on the number of
goods and feasible bundles. Note that $|S|$ denotes the number of elements contained by
the set $S$ or the absolute value of the number $S$.

\citet{BaldwinKlemperer2019} proposed demand types as a geometric description of the possible ways in which an agent's demand can change in response to small price perturbations. 
Take a utility function $u:\Z^n\to\R\cup\{-\infty\}$ with a finite nonempty effective domain and  define its locus of indifference prices (LIP) by
\[
\mathcal T_u=\{p\in\R^n\mid |D_u(p)|>1\}.
\]
Consider a facet of $\mathcal T_u$. Such a facet lies in a hyperplane of the form $\{p\in\R^n\mid p\cdot d=\alpha\}$ for some primitive integer vector $d\in\Z^n$ and $\alpha\in\R$. The vector $d$ is a normal to that facet and captures the net demand change when prices cross the facet. 

\begin{definition}[Unimodular demand type]\label{def:demand-type}
A set $\mathcal D\subset \Z^n$ is a \emph{unimodular demand type} of a utility function $u$ if $\mathcal D$ is a unimodular exchange system and every facet of $\mathcal T_u$ has a normal vector in $\mathcal D$.
\end{definition}
By definition, a unimodular demand type is a property of the derived demand correspondence from prices and the assumed utility function and captures the comparative statics of choice. A unimodular demand type  does not require or imply the concavity of the underlying utility function. 

\begin{definition}[\citealp{BaldwinKlemperer2019}]\label{def:concave-demand-type}
Let $\Omega\subseteq\Z^n$ be a unimodular exchange system. A utility function $u:\Z^n\to\R\cup\{-\infty\}$  with a finite nonempty domain $B\subseteq\Z^n$ 
satisfies the unimodular demand type condition (\(\mathrm{BK}_{\Omega^{\flat}}\)) if the following three properties all hold:
\begin{enumerate}[label={\rm (\roman*)}]
\item \emph{Hole-freeness {\rm (HF):}} $B$ is hole free;
\item \emph{Concave extensibility {\rm (CE):}} $u$ is concave extensible; 
\item \emph{Demand-type restriction {\rm ($\mathrm{DT}_{\Omega^{\flat}}$):}} every edge of the demand polytope $\conv(D_u(p))$ at every $p\in\R^n$ is parallel to a vector in $\Omega$.
\end{enumerate}
\end{definition}
These three conditions are logically independent. In particular, the demand-type restriction does not imply that the domain contains all integer points of its convex hull, and hole-freeness does not imply that a utility agrees with its concave envelope. By demand-complex/price-complex duality in \citet[Proposition~2.20]{BaldwinKlemperer2019}, the facet-normal condition 
in Definition~\ref{def:demand-type} is equivalent to demand-type restriction; see also \cite{NV2024}. 
A demand set containing only one element
has no edge.

We have the following equivalence theorem, showing that  $\Omega^{\flat}$-discrete concavity
has three independent demand-side characterizations.

\begin{theorem}[Equivalence theorem]\label{thm:bk-demand}
Let $\Omega$ be a unimodular exchange system and let
$u:\Z^n\to\R\cup\{-\infty\}$ have a finite nonempty effective domain
$B$. The following statements are equivalent:
\begin{enumerate}[label={\rm (\roman*)}]
\item $u$ satisfies universal gross substitutes
($\mathrm{GS}_{\Omega^{\flat}}$);
\item $u$ satisfies universal single improvement
($\mathrm{SI}_{\Omega^{\flat}}$);
\item $u$ satisfies the unimodular demand type condition (\(\BK\));
\item $u$ is $\Omega^{\flat}$-discrete concave ($\DC$).
\end{enumerate}
\end{theorem}
The first three characterize different demand-side properties of an underlying utility function at varying price vectors,
while the last defines the primitive values of all bundles and their relationship.

\section{Discrete separation and equilibrium existence}
\label{sec:equilibrium}

This section applies \(\Omega^\flat\)-discrete concavity to markets with indivisible goods. It develops a discrete separation result, establishes conditions for competitive equilibrium with integer prices, and examines their necessity and the support of efficient allocations by integer prices.

Consider a market with $n$ different kinds of indivisible goods and $m$ traders or agents. 
The market supply of goods is represented by a nonnegative integer vector $q\in\Z^n_{+}$ and is treated as a variable.  
Let $M=\{1,\ldots,m\}$ denote the set of agents. Each agent $j\in M$ has a quasilinear utility function $U^j:\Z^n\times \R \to \R$
with $U^j(x,m)=u^j(x)+m$, where $u^j:\Z^n\to \R\cup \{-\infty\}$.\footnote{For models with income effect, see,
e.g., \cite{Gale1984}, \cite{Quinzii1984}, \cite{KanekoYamamoto1986}, \cite{LTY1997,LTY2002}, \cite{Yang2000}, \cite{DanilovKoshevoyMurota2001}, \cite{FujishigeYang2002},  \cite{BJKT2023}, \cite{GPZ2024}, and \cite{NV2024}.}  
The market is denoted by $\mathcal M=(u^j,\ j\in M;q)$.

An allocation $X=(x^j,\ j\in M)$ is feasible at supply $q$ if $x^j\in \dom(u^j)$ for all $j$ and $\sum_{j\in M}x^j=q$. Unless otherwise stated, the market is assumed to have at least one feasible allocation.
Let $\mathcal{F}(q)$ denote the set of all feasible allocations at the supply $q$. A feasible allocation $X=(x^j,\ j\in M)$
is \emph{efficient} if 
\[
\sum_{j\in M}u^j(x^j)\ge \sum_{j\in M}u^j(z^j)
\]
for all $Z=(z^j,\ j\in M)\in \mathcal{F}(q)$.

\begin{definition}[Competitive equilibrium]\label{def:competitive-equilibrium}
A competitive equilibrium, or Walrasian equilibrium, is a pair $(p,X)$, where $p\in\R^n$ is a price vector and $X=(x^j,\ j\in M)$ is a feasible allocation at supply
$q\in \Z^n_{+}$ such that $x^j\in D_{u^j}(p)$ for every $j\in M$.
\end{definition}

A competitive equilibrium combines individual optimality with market clearing: at a common price vector \(p\), every agent demands their assigned bundle, and the assigned bundles sum to the aggregate supply \(q\). In an equilibrium pair \((p,X)\), we call \(X\) an equilibrium allocation and \(p\) equilibrium prices, and say that \(X\) is supported by \(p\). The first welfare theorem states that every equilibrium allocation is efficient, maximizing total utility among all feasible allocations.

To establish the existence of competitive equilibrium, we consider the aggregate utility $U$
 of all  $m$ agents in the market and their aggregate effective domain $\dom(U)$:  $U=u^1\oplus\cdots\oplus u^m$ and $\dom (U)=\dom(u^1)+\cdots+\dom(u^m)$.
Clearly, if $u^1$, $\cdots$, $u^m$ are all $\Omega^{\flat}$-discrete concave, then $U$ must be $\Omega^{\flat}$-discrete concave.

The next result shows an integer hyperplane to separate two integer-valued functions and will be used to establish
the existence of competitive equilibrium with integer equilibrium prices.

\begin{theorem}[Discrete separation theorem]\label{thm:separation}
Let $\Omega$ be a unimodular exchange system. Suppose  $f$ is $\Omega^{\flat}$-discrete concave, $g$ is $\Omega^{\flat}$-discrete convex, both $f$ and $g$ are integer-valued,  and $f(x)\le g(x)$ for every $x\in\dom (f)\cap\dom (g)\neq \emptyset$.  Then there exist $a\in\Z$ and $p\in\Z^n$ such that
\begin{equation}\label{eq:affine-separator}
f(x)\le a+p\cdot x\le g(x)\qquad(x\in\Z^n).
\end{equation}

\end{theorem}

The theorem provides an affine separator with both an integer slope and an integer intercept, extending concave–convex separation to functions associated with a common unimodular exchange system. \cite{Frank1982} established integer separation for submodular and supermodular set functions, while \cite{Murota1998,Murota2003}  developed separation results for \(M\)- and \(L\)-convexity. The present result extends the binary-domain framework of 
\cite{LangYang2026} to general finite integer domains.

\begin{theorem}[Competitive equilibrium with integer prices]\label{thm:integer-price-equilibrium}
If all agents have integer-valued $\Omega^{\flat}$-discrete concave utilities for a common unimodular exchange system $\Omega$ and the integer supply $q$ is feasible, then there is a competitive equilibrium with $p\in\Z^n$.
\end{theorem}

Integer prices allow money to be treated as an indivisible commodity, with prices expressed in the same monetary units as valuations. This property is also relevant to dynamic auctions for integer equilibrium prices in markets with unit demand, gross substitutes, gross substitutes and complements, or multiple complements; see \cite{DGS1986}, \cite{GulStacchetti2000}, \cite{Ausubel2006}, \cite{SunYang2009, SunYang2014}, and \cite{ShiouraYang2015}.

\begin{theorem}[Necessity for universal equilibrium existence with integer prices]
\label{thm:necessity}
Let $n\ge 2$ and let $\mathcal U$ be a nonempty class of
finite-domain utilities on $\Z^n_+$ satisfying $0\in \dom(u)$ and
$u(0)=0$ for every $u\in\mathcal U$. Suppose

(i)  for every $u\in\mathcal U$, every $k\in\Z_{++}$, and every $c\in\Z^n$,
the linear perturbation $u_{k,c}$ belongs to $\mathcal U$, where $u_{k,c}(x)=ku(x)+c\cdot x$ with $\dom(u_{k,c})=\dom(u)$; and

(ii) for every $1\le m\le n$, every $u^1,\ldots,u^m\in\mathcal U$,
and every integer supply $q\in\Z^n_+$ for which there exist vectors
$z^j\in\conv(\dom(u^j))$ for all $j\in M$ such that
$\sum_{j=1}^m z^j=q$, there exists a competitive equilibrium
with an integer price vector in the economy
$\mathcal M=(u^j,\ j\in M;q)$.

Then there exists a single unimodular exchange system $\Omega$
such that every $u\in\mathcal U$ is integer-valued on its
effective domain and $\Omega^{\flat}$-discrete concave.
\end{theorem}

The theorem gives a converse to equilibrium existence: under the stated closure and feasibility conditions, universal existence of competitive equilibrium with integer prices requires all utilities in the class to be integer-valued and \(\Omega^\flat\)-discrete concave for a common unimodular exchange system \(\Omega\). This complements the characterization of \cite{BaldwinKlemperer2019}, which combines unimodular demand types with hole-freeness and concave extensibility of a underlying valuation function to guarantee equilibrium across relevant supplies. Here, universal integer-price equilibrium implies these three properties through a single primitive exchange condition and also forces utility values to be integral.

\begin{theorem}[The second welfare theorem with integer prices]\label{thm:second-welfare}
Suppose all agents have integer-valued $\Omega^{\flat}$-discrete concave utilities for a common unimodular exchange system $\Omega$. For every $q\in\dom(U)\cap \Z_+^n$ and every allocation $X$ that is
efficient at supply $q$, there exists an integer price vector $p\in\Z^n$ to support $X$.
\end{theorem}
The proof uses the discrete separation theorem, paralleling the use of continuous separation in the classical second welfare theorem for economies with divisible goods; see \cite{Varian1992}.

 \section{Two examples of $\Omega^{\flat}$-discrete concave functions}
 
In this section, we illustrate \(\Omega^{\flat}\)-discrete concave functions with two examples. \cite{LangYang2026} examined a wide range of environments that give rise to \(\Omega\)-discrete concave functions. These constructions extend readily from the binary domain \(\{0,1\}^n\) to the general integer domain \(\Z^n\).

Let $\Omega$ be a unimodular exchange system and $r=\dim (\operatorname{span}_{\mathbb R}(\Omega))$. Choose any
$r$ linearly independent vectors $c^1,\ldots,c^r\in\Omega$, and let
\[
C=(c^1,\ldots,c^r)\in\mathbb Z^{n\times r}.
\]
Let $L=\operatorname{span}_{\mathbb Z}(\Omega)$. By unimodularity,
the columns of $C$ form a lattice basis of $L$; hence
$L=C\mathbb Z^r$. Choose any left inverse
$P\in\mathbb R^{r\times n}$ of $C$, so that
\begin{equation}\label{eq:PC}
PC=I_r,
\end{equation}
where $I_r$ is the identity matrix of order $r$.
It follows that, for every $v\in L$, $Pv\in\mathbb Z^r$ is the
unique integer vector $q$ satisfying $v=Cq$.
Fix an integer $K\geq 1$ and define the finite effective domain
\begin{equation}\label{eq:domain-physical}
B_K(C)=C\{0,1,\ldots,K\}^r.
\end{equation}
Let  $\Lambda=\operatorname{diag}(\lambda_1,\ldots,\lambda_r)$ with $\lambda_h>0$. Define the symmetric matrix
\begin{equation}\label{eq:H}
H=P^{\mathsf T}\Lambda P.
\end{equation}

\begin{proposition}[General quadratic construction]
\label{prop:general-quadratic}
Let $\Omega\subseteq\mathbb Z^n$ be a unimodular exchange system of rank
$r$, and let $C, P, \Lambda$ and $H$ be specified as in \eqref{eq:PC},
\eqref{eq:domain-physical}, \eqref{eq:H}, and
\eqref{eq:u-physical}.  For any $\beta\in\mathbb R^n$,  the utility function
$u:\mathbb Z^n\to\mathbb R\cup\{-\infty\}$ defined by
\begin{equation}\label{eq:u-physical}
u(x)=\beta^{\mathsf T}x-\frac12x^{\mathsf T}Hx,\quad x\in B_K(C),
\end{equation}
with $u(x)=-\infty$ otherwise, is $\Omega^{\flat}$-discrete concave.
\end{proposition}

More generally, for each $h=1,\ldots,r$, let $\ell_h$ be a nonempty
finite integer interval and let $\phi_h:\ell_h\to\mathbb R$.
Set $B=C(\ell_1\times\cdots\times \ell_r)$. For any $\beta\in\mathbb R^n$,
define
\begin{equation}\label{eq:separable-construction}
u(x)=\beta^{\mathsf T}x+\sum_{h=1}^r\phi_h\bigl((Px)_h\bigr),
\qquad x\in B,
\end{equation}
with $u(x)=-\infty$ otherwise. We say that $\phi_h$ has
\emph{nonincreasing marginal increments} if
\[
\phi_h(t+1)-\phi_h(t)\leq \phi_h(t)-\phi_h(t-1)
\quad\text{whenever }t-1,t,t+1\in \ell_h.
\]

\begin{proposition}[General separable construction]
\label{prop:separable-construction}
If each $\phi_h$ has nonincreasing marginal increments, then
the utility in \eqref{eq:separable-construction} is
$\Omega^{\flat}$-discrete concave.
\end{proposition}

Taking $\ell_h=\{0,\ldots,K\}$ and $\phi_h(t)=-\lambda_h t^2/2$
for every $h$ recovers the quadratic construction.

\section{Conclusion}

This paper develops a class of discrete concave utility functions for economies with indivisible commodities. Its starting point is a single exchange condition imposed directly on the values of feasible integer bundles and associated with a unimodular exchange system \(\Omega\). The condition requires an elementary bilateral adjustment that weakly increases combined utility and prescribes the primitive step when the bundles differ along an elementary direction. This formulation expresses a discrete analogue of diminishing marginal utility while accommodating simultaneous adjustments involving several goods. It applies to general finite integer domains and allows diverse patterns of substitution and complementarity.

The direct utility formulation connects primitive preferences to observable demand behavior. We establish equivalent characterizations through universal gross substitutes, universal single improvement, and unimodular demand types combined with hole-freeness and concave extensibility. These equivalences link bundle comparisons, responses to price changes, local surplus improvements, and demand geometry. They also provide a basis for calculating surplus and welfare gains and losses. In particular, suitable elementary adjustments yield quantitative bounds on the improvement available from a bundle that does not maximize surplus.

Aggregation is another essential feature of the framework. Utilities associated with a common unimodular exchange system remain in the class under max convolution and linear perturbations. Consequently, the structure imposed on individual preferences is preserved when utilities are aggregated across agents and when expenditure is deducted at given prices. The characterization of maximal classes closed under these operations further clarifies the role of unimodularity in connecting individual preferences with aggregate economic outcomes. Explicit quadratic and separable constructions make the framework available for specifying utilities in applications.

The separation and equilibrium results establish the decentralization implications of this structure. For integer-valued utilities associated with a common unimodular exchange system, competitive equilibrium exists at every feasible integer supply, and equilibrium prices can be chosen to be integers. Moreover, every efficient allocation can be supported by integer prices. Under the stated closure and convexified-feasibility conditions, the converse result identifies the same utility structure as necessary for universal equilibrium existence with integer prices. Together, these findings connect primitive utility restrictions, aggregation, and efficient allocation through a common system of elementary exchanges.

An important open question is whether an equally direct utility characterization can be developed for economies with income effects. Suppose preferences are represented by \(U(x,m)\), where \(x\) is an integer bundle and \(m\) denotes money, without requiring the quasilinear form \(U(x,m)=u(x)+m\). Can a transparent exchange condition on \(U\), associated with a common unimodular system, characterize classes of preferences that guarantee competitive equilibrium across feasible endowments? The challenge is that the utility effect of an adjustment now depends on money holdings, so an exchange acceptable at one income level may cease to be acceptable at another. Resolving this question would extend the direct utility approach to a substantially broader range of markets and strengthen its usefulness for welfare analysis and market design.

\newpage
\appendix

\setcounter{section}{0}
\renewcommand{\thesection}{A.\arabic{section}}

\counterwithout{theorem}{section}
\setcounter{theorem}{0}
\renewcommand{\thetheorem}{A.\arabic{theorem}}

\ifdefined\theHtheorem
  \renewcommand{\theHtheorem}{appendix.\arabic{theorem}}
\fi

\counterwithout{lemma}{section}
\setcounter{lemma}{0}
\renewcommand{\thelemma}{A.\arabic{lemma}}

\ifdefined\theHlemma
  \renewcommand{\theHlemma}{appendix.\arabic{lemma}}
\fi

\section{Preliminaries}

We recall the mathematical concepts and notation used in the proofs; see
\cite{Rockafellar1970,Schrijver1986,Ziegler1995}.
Throughout, $\R^n$ is equipped with the standard inner product
$x\cdot y=\sum_{h=1}^n x_hy_h$ and the Euclidean norm
$\|x\|=(x\cdot x)^{1/2}$. We write $e(h)$ for the $h$th standard unit
vector and $\Z_{++}$ for the positive integers. For a nonzero vector $e$,
$\R e=\{te\mid t\in\R\}$ is its direction line. Two nonzero vectors are
parallel, or have the same direction line, if one is a nonzero real multiple
of the other.

For a nonempty set $A\subseteq\R^n$, a finite sum
$z=\sum_{j=1}^m\alpha_j a^j$, with $a^j\in A$ and
$\alpha_j\in\R$, is a linear combination of elements of $A$.
It is an affine combination if $\sum_j\alpha_j=1$, a convex combination
if additionally $\alpha_j\ge0$ for every $j$, and a conic combination
if $\alpha_j\ge0$ without the restriction that the coefficients sum to one.
The linear span $\operatorname{span}_{\R}(A)$, affine hull $\aff(A)$,
convex hull $\conv(A)$, and conic hull $\cone(A)$ consist of the respective
combinations. The integer span $\operatorname{span}_{\Z}(A)$ consists of
finite linear combinations with integer coefficients.
The dimension of a nonempty convex set $S$, denoted by $\dim (S)$, is the
dimension of its affine hull. It is full-dimensional in $\R^n$ if
$\aff(S)=\R^n$.

Points $a^1,\ldots,a^m$ are affinely independent if
\[
 \sum_{j=1}^m\theta_j a^j=0,
 \qquad \sum_{j=1}^m\theta_j=0
 \quad\Longrightarrow\quad
 \theta_1=\cdots=\theta_m=0.
\]
Equivalently, for any fixed $i$, the vectors $a^j-a^i$, $j\ne i$, are
linearly independent. Their convex hull is a simplex of dimension $m-1$.
Affine independence also implies uniqueness of the coefficients in any
representation $v=\sum_j\theta_j a^j$ with $\sum_j\theta_j=0$, whenever
such a representation exists: subtracting two representations gives the
relation in the preceding display.

For sets $P,Q\subseteq\R^n$, their Minkowski sum and difference are
\[
 P+Q=\{x+y\mid x\in P,\ y\in Q\},
 \qquad P-Q=P+(-Q),
\]
where $-Q=\{-y\mid y\in Q\}$. We abbreviate $\{x\}+S$ to $x+S$.
An affine subspace is a translate $a+W=\{a+w\mid w\in W\}$ of a
linear subspace $W$; its dimension is $\dim (W)$. In particular,
$x+\R d$ is an affine line when $d\ne0$.

The open ball of radius $\delta>0$ about $p$ is
$B_\delta(p)=\{q\in\R^n\mid\|q-p\|<\delta\}$.
The interior $\intr(S)$ consists of points $p\in S$ for which
$B_\delta(p)\subseteq S$ for some $\delta>0$.
The relative interior $\relint(S)$ is the interior within $\aff(S)$:
\[
 \relint(S)=
 \bigl\{p\in S\mid
 B_\delta(p)\cap\aff(S)\subseteq S
 \text{ for some }\delta>0\bigr\}.
\]
A set is relatively open when it is open in the specified affine space.
Every nonempty convex set $S$ has nonempty relative interior. Indeed,
choose affinely independent points in $S$ whose affine hull is $\aff(S)$.
Their average has strictly positive barycentric coordinates in their simplex
and hence has a small relative ball contained in that simplex, and therefore
in $S$. We will also use the following consequence: if $p\in\relint(S)$
and $q\in S$, then
\[
 p+\varepsilon(p-q)\in S
 \qquad\text{for all sufficiently small }\varepsilon>0.
\]
This follows because $p-q$ lies in the direction space of $\aff(S)$ and
the displayed point approaches $p$ as $\varepsilon$ decreases to zero.

A hyperplane is a set $K=\{z\in\R^n\mid c\cdot z=t\}$ with
$c\ne0$. It determines the two closed halfspaces
$c\cdot z\le t$ and $c\cdot z\ge t$.
A polyhedron is an intersection of finitely many closed halfspaces, and a
polytope is a bounded polyhedron, equivalently the convex hull of a finite
set of points. A hyperplane supports a set if it meets the set and the set
lies in one of the corresponding closed halfspaces.
A nonempty face of a polyhedron $P$ is a set
\[
 F=\operatorname*{arg\,max}_{z\in P}c\cdot z
\]
for a vector $c\in\R^n$ for which the maximum is attained.
This includes $P$ itself by taking $c=0$; every nonempty proper face is an
intersection with a supporting hyperplane.
A vertex is a zero-dimensional face, equivalently an extreme point, and an
edge is a one-dimensional face. A facet is a face of dimension
$\dim (P)-1$; in particular, a facet of a full-dimensional polyhedron in
$\R^n$ has dimension $n-1$.
We write $\verts(P)$ for the set of vertices of a polytope $P$.
The direction space of a nonempty face $F$ is
$\operatorname{span}_{\R}(F-F)$ and has dimension $\dim (F)$.

We use the following standard vertex and face properties. If
$P=\conv(S)$ for a finite nonempty set $S$, then
$\varnothing\ne\verts(P)\subseteq S$ and
$P=\conv(\verts(P))$.
Every point of $P$ belongs to the relative interior of its unique smallest
containing face. Every face of a face of $P$ is a face of $P$, and every
vertex of a face is a vertex of $P$. Moreover, if a convex combination of
points of $P$ with strictly positive weights belongs to a face $F$, then
every point appearing in that combination belongs to $F$.

For a vertex $a$ of a polytope $P$, the tangent cone at $a$ is
\[
 T_P(a)=\bigl\{d\in\R^n\mid
 a+\varepsilon d\in P\text{ for some }\varepsilon>0\bigr\}.
\]
A polyhedron contains a line if it contains $x+\R d$ for some $x$ and
some nonzero $d$.

Finally, a polytope is integral if all its vertices belong to $\Z^n$.
Every nonempty face of an integral polytope is integral. If all edge
directions of the polytope are parallel to vectors in an arbitrary set $E\subseteq \R^n\setminus\{0\}$, the same
is true of every face.
A sublattice $\Lambda$ of $\Z^n$ is the integer span of a family of
integer vectors. A lattice basis of $\Lambda$ is a linearly independent
family whose integer span is $\Lambda$.
For a linear subspace $L\subseteq\R^n$, the sublattice
$\Lambda=L\cap\Z^n$ consists of all integer points in $L$, and every
lattice basis of this particular sublattice can be extended to a lattice
basis of $\Z^n$.

\section{Proof of Proposition \ref{prop:omega-flat-boolean}}
\begin{proof}Let $B:=\dom(u)$. For distinct $x,y\in B$, $x-y$ is primitive. If $x-y\in\Omega$, the prescribed exchange $d=x-y$ swaps
the bundles. Thus the $\Omega^\flat$ axiom requires each distinct pair to admit some $d\in\Omega$ with
\begin{equation}\label{eq:blp-exchange}
 u(x)+u(y)\le u(x-d)+u(y+d).
\end{equation}
The Boolean axiom requires such a $d$ with $d_h=1$ for any specified $h$ with $x_h>y_h$.
It implies \eqref{eq:blp-exchange} by choosing a differing coordinate and reversing the pair if necessary,
since $\Omega$ is symmetric.

Conversely, assume \eqref{eq:blp-exchange} for every distinct pair. Fix $x,y\in B$ with $x_h>y_h$.
We seek an exchange in $\Gamma_h=\{d\in\Omega\mid d_h=1\}$.
For $k=0,1$, let $V_k(p)$ and $D_k(p)$ denote the maximum and the set of maximizers
of $u(a)-p\cdot a$ over $B_k=\{a\in B\mid a_h=k\}$.

\medskip\noindent\textbf{Step 1. A price bound.}
At any price $p$, take an edge $[a,b]$ of $\conv(D_0(p)\cup D_1(p))$.
The exchange in \eqref{eq:blp-exchange} for the pair $(b,a)$ preserves $a+b$ and thus the number of bundles
in each group.
Total net utility cannot fall, so both new bundles still maximize within their groups.
Their midpoint lies on the edge, so both lie on it. Its only Boolean points are its endpoints.
The exchange must therefore interchange them, giving $b-a\in\Omega$.

The edge graph is connected, so some edge joins $a\in D_0(p)$ to $b\in D_1(p)$.
Along $q+t(p-q)$, $0\le t\le1$, the difference $g=V_1-V_0$ is continuous and piecewise affine.
On each interval of constant maximizers, choose such an edge. The slope of $g$ is then
$(q-p)\cdot(b-a)$ with $b-a\in\Gamma_h$. Summing the changes gives
\[
 g(p)-g(q)\le\max_{d\in\Gamma_h}(q-p)\cdot d.
\]
Rearranging and using $x\in B_1$, $y\in B_0$ gives
\begin{equation}\label{eq:blp-lower}
\begin{aligned}
 \Phi(p,q)&:=V_0(p)+p\cdot x+V_1(q)+q\cdot y+\max_{d\in\Gamma_h}(q-p)\cdot d\\
 &\ge V_1(p)+p\cdot x+V_0(q)+q\cdot y\ge u(x)+u(y).
\end{aligned}
\end{equation}

\medskip\noindent\textbf{Step 2. A fractional exchange.}
Let $\pi$ be a lottery on triples $(a,b,d)\in B_0\times B_1\times\Gamma_h$,
with probabilities $\pi_{abd}$. Bars denote averages under the lottery. Consider the linear program
\[
 \max_{\pi}\sum_{a,b,d}\pi_{abd}\bigl[u(a)+u(b)\bigr]
 \qquad\text{subject to}\qquad
 \bar a=x-\bar d,\qquad \bar b=y+\bar d.
\]
Relax the two equalities with multipliers $p,q$. The dual minimizes
\[
 \max_{a,b,d}\bigl\{u(a)+u(b)+p\cdot(x-a-d)+q\cdot(y-b+d)\bigr\},
\]
which value equals $\Phi(p,q)$. The lottery can now concentrate on one triple, with $a$, $b$ and $d$ chosen independently.

The dual is feasible and bounded below by \eqref{eq:blp-lower}, so LP duality gives optimal prices $p,q$
and an optimal lottery. The price terms cancel on average, so the average of the expression
in braces equals its maximum $\Phi(p,q)$. Every triple with positive probability must attain
all three maxima. Thus $a\in D_0(p)$, $b\in D_1(q)$ and $d$ maximizes $(q-p)\cdot d$ over $\Gamma_h$.

\medskip\noindent\textbf{Step 3. An actual exchange.}
Since $\bar a\in\conv (D_0(p))$ and $\bar b\in\conv (D_1(q))$, the constraints imply that
$\bar d=x-\bar a=\bar b-y$ belongs to both $x-\conv (D_0(p))$ and $\conv (D_1(q))-y$.
Fix any direction $d$ with positive probability. We show that $d$ itself belongs to both polytopes.

Let $Q$ be either polytope. It has integral vertices and lies in the hyperplane $r_h=1$.
Fixing coordinate $h$ at $k$ in Step~1 gives the face $\conv (D_k(p))$, and similarly at $q$.
Translation and reflection preserve edge directions up to sign, so each primitive edge direction of $Q$ lies in $\Omega$.

\noindent The lotteries $\lambda$ on $\Gamma_h$ with $\bar r=\sum_r\lambda_r r\in Q$ form a polytope.
Choose a vertex maximizing $\lambda_d$.
Then $\lambda_d>0$ since the lottery over directions in Step~2 is feasible and gives $d$ positive weight.

Let $F$ be the smallest face of $Q$ containing $\bar r$, so $\bar r$ lies in its relative interior.
Choose primitive edge directions $v^1,\ldots,v^m$ of $F$ that form a basis for the space of
vectors parallel to $F$. We claim that the $v^i$ together with all $r$ such that $\lambda_r>0$
are linearly independent.

Since the $v^i$ are independent, any dependence would give a nonzero vector $\gamma$ such that
$ \gamma_r=0$ whenever $\lambda_r=0$, and $ \sum_r\gamma_r r\in\operatorname{span}_{\R}(\{v^1,\ldots,v^m\})$. Taking the $h$th coordinate gives $\sum_r\gamma_r=0$, since $r_h=1$ and $v^i_h=0$.
For small $\varepsilon>0$, the weights $\lambda\pm\varepsilon\gamma$ remain nonnegative and sum to one.
Their averages $\bar r\pm\varepsilon\sum_r\gamma_r r$ stay in $F$ because $\bar r$ lies in its relative interior
and the change is parallel to $F$. Thus $\lambda$ is the midpoint of two distinct feasible lotteries,
contradicting the choice of $\lambda$ as a vertex.

For any vertex $z$ of $F$, the vector $z-\bar r$ is parallel to $F$, so
$ z=\sum_{r: \,\lambda_r>0}\lambda_r r+\sum_{i=1}^m\alpha_i v^i$. The vectors on the right are independent members of $\Omega$. Since $z$ is integral, unimodularity
makes all coefficients integers. Thus $\sum_r\lambda_r=1$ and $\lambda_d>0$ imply $\lambda_d=1$, so $d=\bar r\in Q$.

The same $d$ works for both choices of $Q$, even if the lotteries differ.
Thus $x-d\in\conv (D_0(p))$ and $y+d\in\conv (D_1(q))$.
An integral average of Boolean bundles forces all bundles with positive weight to agree
coordinate by coordinate. Hence $x-d\in D_0(p)$ and $y+d\in D_1(q)$.
Since $d\in\Gamma_h$ also maximizes $(q-p)\cdot d$, the price terms in \eqref{eq:blp-lower} cancel, and we get
$ u(x-d)+u(y+d)=\Phi(p,q)\ge u(x)+u(y)$.\end{proof}

\section{Auxiliary Lemmas} 

We introduce several auxiliary results which will be used in our proofs.
Throughout this section, let $B$ be the effective domain of
a utility function $u$.  For \(z\in\conv(B)\), the definition in \eqref{eq:envelope} has the following equivalent 
representation
\begin{equation}\label{eq:primal-envelope}
\widetilde u(z)=\max\left\{\sum_{a\in B}\lambda_a u(a)\mid\lambda_a\ge0,\ \sum_{a\in B}\lambda_a=1,\ \sum_{a\in B}\lambda_a a=z\right\}.
\end{equation}
Here for \(z\notin\conv(B)\), the infimum is \(-\infty\). Thus, \(\widetilde u\) is the concave closure of \(u\) and is concave on \(\conv(B)\); see \citet[Thm.~5.6 and Cor.~17.1.5]{Rockafellar1970}.

The following result is due to  \citet[Definitions~2.10 and~2.15,
Proposition~2.16, and Lemmas~2.17--2.18]{BaldwinKlemperer2019}. Recall that for each $p\in\R^n$, the convex hull $\conv(D_u(p))$
of the demand set $D_u(p)$ is called the \emph{demand polytope} of $u$ at $p$.

\begin{lemma}[Coverage and discrete concavity]\label{lem:demand-cells}
Let $u$ be a utility function with the effective domain $B$. Then
\begin{enumerate}[label={\rm (\roman*)},nosep]
\item  $\conv(B)=\bigcup_{p\in\R^n}\conv(D_u(p))$;

\item The function $u$ is discrete concave if and only if 
$D_u(p)$ is hole free for all $p\in \R^n$. In this case every $x\in B$ has a supporting price.
\end{enumerate}
\end{lemma}

\begin{lemma}\label{lem:perturb}
For every \(p,h\in\R^n\) and all sufficiently small $\varepsilon>0$,
\begin{equation}\label{eq:perturb}
D_u(p-\varepsilon h)=\argmax_{a\in D_u(p)}h\cdot a.\end{equation}
Then every nonempty face of \(\conv(D_u(p))\) equals \(\conv(D_u(q))\) for some
\(q\in\R^n\).
\end{lemma}

\begin{proof}
Since $B$ is finite, for sufficiently small $\varepsilon>0$,
the perturbation $p-\varepsilon h$ preserves all strict surplus
comparisons at $p$. For every $a\in D_u(p)$,
\[
v_{p-\varepsilon h}(a)=V_u(p)+\varepsilon h\cdot a,
\]
which proves \eqref{eq:perturb}.

For any nonempty face $F$ of $\conv(D_u(p))$, choose $h$
such that $F=\argmax_{a\in\conv(D_u(p))} h\cdot a$. By \eqref{eq:perturb},
we have $D_u(p-\varepsilon h)=D_u(p)\cap F$. Since the latter set contains every vertex of $F$, we obtain
$F=\conv(D_u(p-\varepsilon h))$.
\end{proof}
 
 The following lattice decomposition property can be found in \cite{TranYu2019}.

\begin{lemma} \label{lem:lattice-decomposition}
Let $\Omega$ be a unimodular exchange system, and let
$P,Q\subseteq\mathbb R^n$ be nonempty integral polytopes whose edge directions are parallel to vectors in \(\Om\).  Then
\[
(P+Q)\cap\mathbb Z^n
=
(P\cap\mathbb Z^n)+(Q\cap\mathbb Z^n).
\]
\end{lemma}

Below for $x\in\R^n$ and $r\in\R^n\setminus\{0\}$, write
$x+\R r=\{x+tr\mid t\in\R\}$ for the line through $x$ parallel to $r$.

\begin{lemma}\label{lem:line}Let $\Omega$ be a unimodular exchange system. Let $C$ be an integral polytope whose edge directions are parallel to vectors in \(\Om\), $x\in\Z^n$,
and $r\in\Omega$. If $C\cap(x+\R r)$ is nonempty,
then both endpoints of this intersection are integral.
In particular, if $x\in C$ and $x+\delta r\in C$
for some $\delta>0$, then $x+r\in C$.
\end{lemma}

\begin{proof}
Let $a$ be an endpoint of $C\cap(x+\R r)$, and let $F$ be
the smallest face of $C$ containing $a$. Since $a\in\relint(F)$, if $F$ contained another point on
$x+\R r$, then $a+\varepsilon r$ and $a-\varepsilon r$
would both belong to $F\subseteq C$ for sufficiently small
$\varepsilon>0$, contradicting that $a$ is an endpoint. Hence $F\cap(x+\R r)=\{a\}$. Choose $M\in\Z_{++}$ with $a\in S:=x+[-Mr,Mr]$.
Both $F$ and $-S$ are integral polytopes whose edge directions are parallel to vectors in \(\Om\), and
$0\in F-S$. Lemma~\ref{lem:lattice-decomposition} gives
$0=a'-b'$ with $a'\in F\cap\Z^n$ and $b'\in S\cap\Z^n$.
Thus $a'=b'\in F\cap S=\{a\}$, so $a\in\Z^n$.

Under the additional hypotheses, the positive endpoint is $x+Tr$
with $T\geq\delta>0$. The same calculation gives
$T\in\Z_{++}$, so $x+r\in[x,x+Tr]\subseteq C$.
\end{proof}

\section{Proof of Proposition \ref{prop:substitutes-complements}}
\begin{proof}Put $a=x\wedge y$ and $b=x\vee y$. Since $a+b=x+y$,
Lemma~\ref{lem:demand-cells}(i) gives a cell $\conv(D_u(p))$ containing
their common midpoint. By Proposition~\ref{prop:basic-properties}(iii),
$\conv(D_u(p))$ has edge directions in $\Omega$ and all its integer points
are demanded. For either diagonal $[c,c+r]$ with $r\in\Omega$,
the section along $c+\R r$ contains $c+r/2$. Its endpoint
parameters are integers by Lemma~\ref{lem:line}, so it contains
$c$ and $c+r$. Both are therefore demanded.

If $b-a\in\Omega$, then $v_p(x)+v_p(y)\le v_p(a)+v_p(b)$.
If $x-y\in\Omega$, the inequality reverses. In both cases the price
terms cancel.\end{proof}

\section{Proof of Proposition \ref{prop:dis-con}}

\begin{proof}
Let $B=\dom(u)$ and let $z=\sum_{j=1}^t\lambda_j x^j\in\Z^n$,
$\lambda_j\geq 0$, $\sum_{j=1}^t\lambda_j=1$.
Discarding terms with zero weight, we may assume that
$x^1,\ldots,x^t\in B$, since otherwise the desired inequality
holds trivially.

By Proposition~\ref{prop:basic-properties}(i)--(ii), $B$ is
hole free and $u$ admits a concave extension $\widetilde u$
to $\conv(B)$. Hence $z\in\conv(B)\cap\Z^n=B$. By concavity
of $\widetilde u$, we obtain
$u(z)=\widetilde u(z)
\geq \sum_{j=1}^t\lambda_j\widetilde u(x^j)
=\sum_{j=1}^t\lambda_j u(x^j)$. Thus $u$ is discrete concave.
\end{proof}

\section{Proof of Proposition~\ref{prop:basic-properties}}\label{app:basic-properties}

\begin{proof}
Fix prices $p$. For distinct $x,y\in D_u(p)$, the exchange in \eqref{eq:dc} satisfies
\[
 2V_u(p)=v_p(x)+v_p(y)
 \le v_p(x-d)+v_p(y+d)\le 2V_u(p).
\]
Thus both new bundles are demanded. If $[x,y]$ is an edge of $\conv(D_u(p))$,
the midpoint of the two new bundles lies on that edge. The face
property puts both bundles on it, so the edge is parallel to
$d\in\Omega$. Moreover, if $x-y=kr$ for some $r\in\Omega$ and $k\in\Z_{++}$,
the prescribed exchange gives $x-r\in D_u(p)$.

We show that $D_u(p)$ is hole free. For $z\in \conv(D_u(p))\cap\Z^n$, induct on
the dimension of the smallest face $F$ containing $z$.
If $\dim(F)=0$, then $z$ is a vertex and belongs to $D_u(p)$.
Otherwise, take a primitive edge direction
$r\in\Omega$ of $F$. Since $z\in\relint(F)$, the endpoints of
$F\cap(z+\R r)$ lie in proper faces of $F$. By
Lemma~\ref{lem:line}, they are
$z-mr$ and $z+kr$ for positive integers $m,k$.
Both are demanded by induction. Keeping $z-mr$
fixed and applying the prescribed exchange successively
to the pairs $(z+jr,z-mr)$ for $j=k,k-1,\ldots,1$,
we obtain $z+(j-1)r\in D_u(p)$ at each step. In particular, $z\in D_u(p)$.
This proves (iii). Since every demand set is hole free, Lemma~\ref{lem:demand-cells}(ii)
gives (i) and (ii). 
\end{proof}

 \section{Proof of Theorem~\ref{thm:closure}}\label{app:maxconv}

\begin{lemma}[Fractional allocation rounding]
\label{mc:lem:fractional}
Let $\Omega$ be a unimodular exchange system, and let
$u,v$ be $\Omega^{\flat}$-discrete concave with finite
nonempty effective domains $B_u,B_v$.
Suppose probability vectors $\lambda,\mu$ satisfy
\begin{equation}\label{mc:eq:mean}
\sum_{a\in B_u}\lambda_a a+
\sum_{b\in B_v}\mu_b b=z\in\Z^n.
\end{equation}
Then there exist $a\in B_u,b\in B_v$ with $a+b=z$ and
\begin{equation}\label{mc:eq:fractional}
u(a)+v(b)\ge
\sum_{c\in B_u}\lambda_cu(c)+
\sum_{e\in B_v}\mu_ev(e).
\end{equation}
\end{lemma}

\begin{proof}
Maximize the right-hand side of \eqref{mc:eq:fractional}
over probability vectors satisfying \eqref{mc:eq:mean},
and denote the optimum by $F(z)$.
This is a feasible, bounded finite linear program.
Its dual has an optimal price $p\in\R^n$ satisfying
\begin{equation}\label{mc:eq:dual}
F(z)=V_u(p)+V_v(p)+p\cdot z.
\end{equation}
Complementary slackness implies that optimal probability
vectors are supported on $D_u(p)$ and $D_v(p)$. Hence $z\in \conv(D_u(p))+\conv(D_v(p))$.

By the individual demand properties established in
Proposition~\ref{prop:basic-properties}, both demand sets are hole free
and both polytopes have edge directions in $\Omega$.
Thus Lemma~\ref{lem:lattice-decomposition} gives
$z=a+b$,  with $a\in D_u(p)$ and  $b\in D_v(p)$. Consequently,
\[
u(a)+v(b)
=V_u(p)+V_v(p)+p\cdot z
=F(z),
\]
which is at least the value of the originally given weights.
\end{proof}

\begin{proof}[Proof of Theorem~\ref{thm:closure}]
Let $w=u\oplus v$, whose effective domain is finite and nonempty.
Fix distinct $x,y\in\dom (w)$, write $x-y=kr$ with
$k\in\Z_{++}$ and $r$ primitive, and choose maximizing
decompositions $x=a+b$, $y=c+e$,
$w(x)=u(a)+v(b)$, and $w(y)=u(c)+v(e)$.

If $r\notin\Omega$, then, interchanging the two utilities
if necessary, we may assume $a\ne c$.
Applying $\DC$ to $u$ at $a,c$ gives $d\in\Omega$ with
$a-d,c+d\in\dom (u)$ and
\[
\begin{aligned}
w(x-d)+w(y+d)
&\ge u(a-d)+v(b)+u(c+d)+v(e)\\
&\ge u(a)+v(b)+u(c)+v(e)
=w(x)+w(y).
\end{aligned}
\]
Thus the required exchange is feasible and satisfies
the inequality.

If $r\in\Omega$, put $\theta=1/k$.
Mix the chosen decompositions with weights
$(1-\theta,\theta)$ and then with reversed weights.
Their aggregate bundles are
$x-r=(1-\theta)x+\theta y$ and
$y+r=\theta x+(1-\theta)y$, both integral.
Lemma~\ref{mc:lem:fractional} therefore gives
$x-r,y+r\in\dom (w)$ and
\[
\begin{aligned}
w(x-r)&\ge(1-\theta)w(x)+\theta w(y),\\
w(y+r)&\ge\theta w(x)+(1-\theta)w(y).
\end{aligned}
\]
Adding proves the exchange inequality with the prescribed
direction $d=r$.

Hence $w$ satisfies $\DC$. Closure under finite max
convolution follows by induction.
\end{proof}

\section{Proof of Theorem \ref{thm:maximality}}

\begin{lemma}[Demand along an exchange direction]\label{lem:step}
Let $\mathcal G$ be a class of discrete concave functions
with finite nonempty effective domains, closed under max
convolution and linear perturbations. Suppose that for some
$w\in\mathcal G$ and $b\in\R^n$,
\begin{equation}\label{eq:segment}
 D_w(b)=\{a,a+d,\ldots,a+Ld\},
\end{equation}
for some  $a\in\Z^n$, $d\in\Z^n\setminus\{0\}$, and $L\in\Z_{++}$. Then, for every $u\in\mathcal G$ and $x\in\dom(u)$, we have
$ p\in\argmax_{q\in C_x}q\cdot d$
 implies $x-d\in D_u(p)$.\end{lemma}

\begin{proof}
Fix $p\in\argmax_{q\in C_x}q\cdot d$ and suppose that
$x-d\notin D_u(p)$.
Since $x\in D_u(p)$ and $a\in D_w(b)$, the split $(x,a)$
attains the sum of the individual maxima in
$(u_p\oplus w_b)(x+a)$.
Any other optimal split must therefore be $(x-jd,a+jd)$
with $x-jd\in D_u(p)$ for some $1\le j\le L$.
By discrete concavity of $u_p$, $x-d=(1-1/j)x+(1/j)(x-jd)\in D_u(p)$,
a contradiction. Thus $(x,a)$ is the unique optimal split.

Since there are finitely many feasible splits, $(x,a)$
remains optimal at $x+a$ for
$W=u_{p+\varepsilon d}\oplus w_b$
whenever $\varepsilon>0$ is sufficiently small.
Both closure properties give $W\in\mathcal G$.
By discrete concavity of $W$, there exists a supporting
price $q$ such that $x+a\in D_W(q)$.
Holding either component fixed shows that the other
maximizes net utility at $q$. Hence
$p+\varepsilon d+q\in C_x$, with $a\in D_w(b+q)$. Since $a$ and $a+d$ are both demanded at $b$ and $a$
remains demanded at $b+q$, we have $q\cdot d\ge0$.
Consequently,
\[
 (p+\varepsilon d+q)\cdot d
 \ge p\cdot d+\varepsilon\|d\|^2>p\cdot d,
\]
contradicting the choice of $p$.
\end{proof}

\begin{proof}[Proof of Theorem~\ref{thm:maximality}]
Let $\mathcal D_\Omega$ denote the class of all
$\Omega^\flat$-discrete concave functions. By the max
convolution closure theorem and invariance under linear
perturbations, $\mathcal D_\Omega$ is closed under both
operations.

For any discrete concave function
$u:\Z^n\to\R\cup\{-\infty\}$ with a finite nonempty effective
domain, let $E(u)$ be the set of primitive
edge directions of $\conv (D_u(p))$ over all $p\in\R^n$,
including both orientations.

\textbf{Only if.} We first show that every class $\mathcal G$ of discrete
concave functions closed under both operations is contained
in some $\mathcal D_\Omega$, without using maximality. Set
$E=\bigcup_{u\in\mathcal G}E(u)$. If $E=\emptyset$, every domain
is a singleton. Thus the signed unit vectors suffice when $E=\emptyset$.

Suppose $E\ne\emptyset$. For each $d\in E$,
Lemma~\ref{lem:perturb} gives $w\in\mathcal G$ and
$b\in\R^n$ such that
$\conv (D_w(b))=[a,a+Ld]$ for some $a\in\Z^n$
and $L\in\Z_{++}$.
Since $D_w(b)$ is hole free and $d$ is primitive,
\eqref{eq:segment} holds. Fix any linearly independent $r^1,\ldots,r^k\in E$.
For each $j$, choose $w^j,b^j,a^j,L_j$ as above
with $d=r^j$. Let $v^j(z)=w^j(z)-b^j\cdot z$ and
$U=v^1\oplus\cdots\oplus v^k$.
The two closure properties give $U\in\mathcal G$, and
$D_U(0)=\sum_{j=1}^kD_{v^j}(0)
      =\sum_{j=1}^kD_{w^j}(b^j)$. Since $U$ is discrete concave, $D_U(0)$ is hole free.

Suppose $\sum_j\alpha_jr^j\in\Z^n$. Subtracting integer
parts, we may assume $0\leq\alpha_j<1$. Then
$\sum_j(a^j+\alpha_jr^j)
\in\conv (D_U(0))\cap\Z^n=D_U(0)$.
By primitivity and linear independence of the $r^j$,
each $\alpha_j$ must be an integer. Thus $E$ is
unimodular. 

To see that $E$ is finite, suppose $r,s\in E$ satisfy the
following condition: for each coordinate $i$, $r_i$ and $s_i$
are either both even or both odd. Then every coordinate of
$r+s$ is even, so $(r+s)/2\in\Z^n$. By unimodularity, $r$ and $s$ must be linearly dependent,
and primitivity gives $s=\pm r$. Each of the finitely many patterns therefore accounts for at most two vectors, so $E$ is finite. Taking $\Omega=E$, we obtain a unimodular
exchange system.

Fix $u\in\mathcal G$. Take distinct $x,y\in\dom u$ with $x-y=kr$ as in \eqref{eq:dc}.
If $r\in\Omega$, adding the concavity inequalities at
$x-r=(1-1/k)x+y/k$ and $y+r=x/k+(1-1/k)y$ gives \eqref{eq:dc} with $d=r$.
Otherwise, since $E(u)\subseteq\Omega$ and both price sets are nonempty,
Lemma~\ref{lem:price-separation} gives $d\in\Omega$ satisfying \eqref{eq:sep}.
Let $p\in C_x$ and $q\in C_y$ attain the maximum and minimum,
respectively. Since $d,-d\in E$, \eqref{eq:segment} holds for both
directions.  Applying Lemma \ref{lem:step} to $(x,d)$ and $(y,-d)$
gives $x-d\in D_u(p)$ and $y+d\in D_u(q)$. Hence
\[
 u(x)-u(x-d)=p\cdot d\le q\cdot d=u(y+d)-u(y).
\]
Consequently, $\mathcal G\subseteq\mathcal D_\Omega$.

Now suppose $\mathcal G$ is maximal. Since $\mathcal D_\Omega$
is closed under both operations, $\mathcal G=\mathcal D_\Omega$.
For each primitive $d$, let $s_d$ equal zero on $\{0,d\}$
and $-\infty$ elsewhere. Since only a swap is feasible,
$s_d\in\mathcal D_\Omega$ exactly when $d\in\Omega$.
Thus $\Omega$ is unique.

If $\Omega\subsetneq\Omega'$ for some unimodular system
$\Omega'$, then $\mathcal G\subseteq\mathcal D_{\Omega'}$,
since discrete concavity supplies any newly required exchange
as above. The inclusion is strict by considering $s_d$ for
$d\in\Omega'\setminus\Omega$, contradicting maximality of
$\mathcal G$. Thus $\Omega$ is maximal.

\textbf{If.} Let $\mathcal G=\mathcal D_\Omega$ with $\Omega$
maximal. Then $\mathcal G$ is closed under both operations.
For any class $\mathcal H\supseteq\mathcal G$ of discrete
concave functions closed under both operations, the preceding
argument gives $\mathcal H\subseteq\mathcal D_{\Omega'}$
for some unimodular system $\Omega'$.
Since $s_d\in\mathcal H$ for every $d\in\Omega$, we have
$\Omega\subseteq\Omega'$. By maximality, $\Omega=\Omega'$,
so $\mathcal G=\mathcal H$.\end{proof}

\section{Proof of Proposition \ref{prop:lec-gs-welfare}}

\begin{proof}
If $x\in D_u(p')$, then
$V_u(p')-V_u(p)=v_{p'}(x)-v_p(x)=-\delta x_h$.
Otherwise, the demand times form a closed interval containing
zero, so $0\le\tau<|\delta|$.
Since USI is invariant under reflection, Theorem~\ref{thm:bk-demand}
implies that UGS admits an equivalent price-decrease formulation. Then
there exists $d\in\Omega$ with $d_h>0$ and
$x-sd\in D_u(q)$.
Since $x,x-sd\in D_u(q)$, we have
$u(x-sd)-u(x)=-s q\cdot d$. Therefore,
\[
\begin{aligned}
V_u(p')-V_u(p)
&\ge v_{p'}(x-sd)-v_p(x)\\
&=u(x-sd)-u(x)+s p'\cdot d-\delta x_h\\
&=s(p'-q)\cdot d-\delta x_h\\
&=-\delta x_h+(|\delta|-\tau)d_h,
\end{aligned}
\]
where the last equality follows from
$p'-q=s(|\delta|-\tau)e(h)$.
\end{proof}

\section{Proof of Proposition \ref{prop:lec-si-welfare}}

\begin{proof}
Let $B=\dom(u)$ and $M=\max_{\substack{d\in\Omega\\x+d\in B}}
\{v_p(x+d)-v_p(x)\}>0$. By USI, $x\in D_u(p+a)$ holds exactly when
$a\cdot d\ge v_p(x+d)-v_p(x)$ for $d\in\Omega$ with $x+d\in B$.
By Theorem~\ref{thm:bk-demand}, $u$ satisfies (HF) and (CE).
Hence, by Lemma~\ref{lem:demand-cells}(ii), there exists
$p^0\in\R^n$ such that $x\in D_u(p^0)$.
Thus these inequalities are feasible by taking $a=p^0-p$.
Fix $y\in D_u(p)$. Every such $a$ satisfies
$a\cdot(y-x)\ge V_u(p)-v_p(x)$.
Minimizing this linear form and taking a basic dual optimum
therefore gives independent   
$d^1,\ldots,d^k\in\Omega$ and $\alpha_j\ge0$ such that $y-x=\sum_{j=1}^k\alpha_jd^j$ and
\[
V_u(p)-v_p(x)\le M\sum_{j=1}^k\alpha_j.
\]

USI at a price with a unique demanded bundle implies that
the feasible $\Omega$-step graph on $B$ is connected.
Thus $x$ and $y$ can be joined by at most $|B|-1$ steps. Extend $d^1,\ldots,d^k$ to a basis of
$\operatorname{span}_{\R}(\Omega)$.
By the coefficient property \eqref{U}, every vector in $\Omega$ has
coordinates in $\{-1,0,1\}$ in this basis. The path from $x$ to $y$ therefore gives
$0\le\alpha_j\le |B|-1$. Since $k\le n$,
$V_u(p)-v_p(x)\le Mn(|B|-1)$. A direction attaining $M$ gives the lower bound. Feasibility gives the upper bound.
\end{proof}

\section{Independence of ($\mathrm{DT}_{\Omega}$), (HF), and (CE)}\label{app:independence}

Let $\Omega=\{\pm e(1),\pm e(2)\}\subseteq\Z^2$. This is a full-rank unimodular exchange system. Choose $v\in\{e(1),e(1)+e(2)\}$ and $B=\{tv \mid t\in T\}$, where $T\subseteq\{0,\ldots,K\}$ contains $0,K$. Give the endpoints utility zero and all intermediate bundles nonpositive utility. The only nontrivial demand polytope is $[0,Kv]$, so $\mathrm{DT}_{\Omega}$ holds precisely when $v=e(1)$. The condition (HF) holds exactly when $T=\{0,\ldots,K\}$, while the concave envelope is identically zero and (CE) holds exactly when all listed utilities are zero. It suffices to consider the following four cases.
\begin{center}\begin{tabular}{ccclccc}\toprule
 & $v$ & $T$ & Utilities in increasing $t$ & $\mathrm{DT}_{\Omega^{\flat}}$ & HF & CE\\\midrule
1 & $e(1)$ & $\{0,1\}$ & $(0,0)$ & Yes & Yes & Yes\\
2 & $e(1)$ & $\{0,2\}$ & $(0,0)$ & Yes & No & Yes\\
3 & $e(1)$ & $\{0,1,2\}$ & $(0,-1,0)$ & Yes & Yes & No\\
4 & $e(1)+e(2)$ & $\{0,1\}$ & $(0,0)$ & No & Yes & Yes
\\\bottomrule
\end{tabular}\end{center}

 Case 1 satisfies all three conditions: utility is constant on the
integer points of a unit segment in an elementary direction. Case 2 fails only HF because the integer midpoint $e(1)$ is missing. Case 3 fails only CE because the midpoint utility $-1$ lies below
the average endpoint utility $0$. Case 4 fails only $\mathrm{DT}_{\Omega}$ because its demand segment
has direction $e(1)+e(2)$, which is not parallel to any vector in $\Omega$. Hence, none of
$\mathrm{DT}_{\Omega^{\flat}}$, HF, and CE is implied by
the conjunction of the other two.

\section{Proof of Theorem~\ref{thm:bk-demand}}

\begin{lemma}[Supporting prices and utility differences]
\label{lem:price-bound}
Let $\Omega$ be a unimodular exchange system and let $u$
have a finite nonempty effective domain $B_u$.
Suppose that, for every $p\in\R^n$, $D_u(p)$ is hole free
and every edge direction of $\conv (D_u(p))$ is parallel to a vector
in $\Omega$.
For any $x\in B_u$ with $C_x\ne\emptyset$ and $d\in\Omega$,
if $p\cdot d$ is bounded above on $C_x$, then
$x-d\in B_u$ and
\begin{equation}\label{eq:price-bound}
 \max_{p\in C_x}p\cdot d=u(x)-u(x-d).
\end{equation}
\end{lemma}

\begin{proof}
Choose a maximizer $p$, which exists since $C_x$ is a
nonempty polyhedron. Since
\[
 C_x=\{q\mid q\cdot(x-z)\le u(x)-u(z),\ z\in B_u\},
\]
the constraints binding at $p$ correspond precisely to
$z\in D_u(p)$. By linear programming optimality,
\[
 d=\sum_{z\in D_u(p)}\lambda_z(x-z)
 \qquad\text{for some }\lambda_z\ge0.
\]
Thus, for sufficiently small $\varepsilon>0$,
\[
 x-\varepsilon d
 =\Bigl(1-\varepsilon\sum_z\lambda_z\Bigr)x+\varepsilon\sum_z\lambda_z z
 \in\conv (D_u(p)).
\]
By Lemma~\ref{lem:line} and hole-freeness,
$x-d\in D_u(p)$. Since both $x$ and $x-d$ are demanded
at $p$, we obtain $p\cdot d=u(x)-u(x-d)$, as required.
\end{proof}

Now we prove Theorem~\ref{thm:bk-demand}. 
\begin{proof}
\emph{(i) $\Rightarrow$ (iii).}
Let $[a,b]$ be a demand edge. By \eqref{eq:perturb}, choose $p$
such that $\conv(D_u(p))=[a,b]$. Orient the endpoints so that $a_h>b_h$
for some $h$. Any increase in $p_h$ makes $b$ strictly better than
$a$, so the exit time of $a$ is zero. By Definition~\ref{def:gs}(i),
$a-d\in D_u(p)\subseteq[a,b]$ for some $d\in\Omega$ with $d_h>0$.
Hence the edge is parallel to $d$.

Now fix any $p$ and $a,b\in D_u(p)$ with $a-b=kr$,
$r\in\Omega$ and $k\in\Z_{++}$. Exchanging $a,b$ and reversing $r$
if necessary, assume $r_h>0$ for some $h$.
Again the exit time of $a$ is zero, so Definition~\ref{def:gs}(ii)
gives $a-r\in D_u(p)$. Repeating with $b$ fixed fills
the segment.  The  same induction as in the proof of
Proposition~\ref{prop:basic-properties} shows that every demand set is hole-free. Lemma~\ref{lem:demand-cells}(ii) gives (HF) and (CE).

\medskip
\noindent\emph{(ii) $\Rightarrow$ (i).}
Fix $x\in D_u(p)$ and $h\in N$. Unless $x$ remains demanded
forever, the demand times form a closed interval $[0,\tau]$.
Put $q=p+\tau e(h)$. For sufficiently small $\varepsilon>0$,
$x$ is no longer demanded at $q+\varepsilon e(h)$ and every
bundle improving on $x$ there belongs to $D_u(q)$.
By Definition~\ref{def:si}(i), some $x+d$ improves on $x$.
Since the two bundles tie at $q$, the gain is $-\varepsilon d_h>0$.
Taking $r=-d$ proves the first UGS clause.
If $y\in D_u(q)$ and $x-y=kr$ with $r\in\Omega$ and $r_h>0$,
the surplus at $y$ exceeds that at $x$ by $\varepsilon kr_h$.
By Definition~\ref{def:si}(ii), $x-r$ also improves on $x$,
so $x-r\in D_u(q)$.

\medskip
\noindent\emph{(iii) $\Rightarrow$ (ii).}
Suppose $v_p(y)>v_p(x)$. By (HF), (CE) and
Lemma~\ref{lem:demand-cells}(ii), $x$ has a supporting price $p^0$.
Let $q$ be the last price on $[p^0,p]$ at which $x$ is demanded.
Some $z\in D_u(q)$
has $v_p(z)>v_p(x)$. Otherwise all ties at $q$ would weakly
favor $x$ toward $p$, and all strict comparisons would persist
just beyond $q$.
Put $h=q-p$. Then $h\cdot(z-x)=v_p(z)-v_p(x)>0$.

Write $x$ as a convex combination of vertices of $\conv(D_u(q))$.
Some vertex $a$ with positive weight $\lambda$ satisfies
$h\cdot a\le h\cdot x<h\cdot z$. An incident edge $[a,b]$
therefore has $h\cdot(b-a)>0$. By the edge restriction,
$b-a=md$ for $m\in\Z_{++}$ and $d\in\Omega$.
Replacing $a$ by $b$ in the combination gives
$x+\lambda md\in \conv (D_u(q))$. By Lemma~\ref{lem:line} and hole-freeness,
$x+d\in D_u(q)$. Hence
$v_p(x+d)-v_p(x)=(q-p)\cdot d>0$.

If $y-x=kr$ with $r\in\Omega$ and $k\in\Z_{++}$, discrete
concavity at $x+r=(1-1/k)x+y/k$ gives
$v_p(x+r)-v_p(x)\ge (v_p(y)-v_p(x))/k>0$.
This proves both USI clauses.

\medskip
\noindent\emph{(iii) $\Rightarrow$ (iv).}
By Lemma~\ref{lem:demand-cells}(ii), every bundle in $B_u$
has a supporting price and every demand set is hole free.
Moreover, $E(u)\subseteq\Omega$.

Fix distinct $x,y\in B_u$ and write $x-y=kr$, where
$k\in\Z_{++}$ and $r$ is primitive.
If $r\in\Omega$, take $d=r$, since demand optimality gives
\[
 p\cdot r\le \frac{1}{k}(u(x)-u(y))\le q\cdot r
 \qquad\text{for all }p\in C_x,\ q\in C_y.
\]
Otherwise, Lemma~\ref{lem:price-separation} gives
$d\in E(u)\subseteq\Omega$ satisfying \eqref{eq:sep}.
In either case,
\[
 p\cdot d\le q\cdot d
 \qquad\text{for all }p\in C_x,\ q\in C_y.
\]
Since both price sets are nonempty, $p\cdot d$ is bounded
above on $C_x$ and $q\cdot(-d)$ is bounded above on $C_y$.
Applying Lemma~\ref{lem:price-bound} to $(x,d)$ and
$(y,-d)$ gives $x-d,y+d\in B_u$ and
\[
 u(x)-u(x-d)
 =\max_{p\in C_x}p\cdot d
 \le\min_{q\in C_y}q\cdot d
 =u(y+d)-u(y).
\]
Rearranging yields \eqref{eq:dc}, proving (iv).

\medskip
\noindent\emph{(iv) $\Rightarrow$ (iii).}
This follows from Proposition~\ref{prop:basic-properties}.
\end{proof}

\section{Proof of Theorem \ref{thm:separation}}

\begin{proof}
By symmetry of $\Omega$, $v(t)=-g(-t)$ satisfies $\DC$.
By Theorem~\ref{thm:closure}, so does the integer-valued function
\[
 h(z)=(f\oplus v)(z)=\max_{x-y=z}\{f(x)-g(y)\}.
\]
Since $f\le g$ on the nonempty intersection of their domains,
$-\infty<h(0)\le 0$.

Let $L=\spanR(\dom(h))$ and consider the polyhedron
\[
 C=\{q\in L\mid q\cdot z\ge h(z)-h(0)
                 \text{ for all }z\in\dom(h)\}.
\]
By Proposition~\ref{prop:basic-properties}(iii) and
Lemma~\ref{lem:demand-cells}(ii), $0$ admits a supporting price
for $h$. Its orthogonal projection onto $L$ belongs to $C$.
Since $\dom(h)$ spans $L$, $C$ contains no line and hence
has a vertex $q$.

The binding constraints at $q$ are indexed by $D_h(q)$,
which spans $L$. Indeed, otherwise some nonzero $d\in L$
orthogonal to $D_h(q)$ would give $q\pm\varepsilon d\in C$
for all sufficiently small $\varepsilon>0$,
contradicting extremality.

Since $0\in D_h(q)$, the edge directions of $\conv(D_h(q))$
span $L$. By Proposition~\ref{prop:basic-properties}(iii),
choose a basis $r^1,\ldots,r^s\in\Omega$ of $L$ from
the primitive edge directions. Write the corresponding edges
as $[b^i,b^i+m_i r^i]$, with $m_i\in\Z_{++}$.
Since $D_h(q)$ is hole free, both $b^i$ and $b^i+r^i$
are demanded. Thus
\[
 q\cdot r^i=h(b^i+r^i)-h(b^i)\in\Z.
\]
Extend these vectors to a unimodular basis
$r^1,\ldots,r^n$ of $\Z^n$. Define $p$ by
$p\cdot r^i=q\cdot r^i$ for $i\le s$ and
$p\cdot r^i=0$ for $i>s$. Unimodularity gives $p\in\Z^n$.
Since $p$ and $q$ agree on $L$, we still have $0\in D_h(p)$.

For every $x\in\dom(f)$ and $y\in\dom(g)$,
\[
 f(x)-g(y)\le h(x-y)\le h(0)+p\cdot(x-y)
 \le p\cdot(x-y).
\]
Taking the maximum over $x$ gives
$a:=V_f(p)\le g(y)-p\cdot y$.
Since $a\in\Z$ and $f(x)\le a+p\cdot x$ by definition,
\eqref{eq:affine-separator} follows.
\end{proof}

\section{Proof of Theorem \ref{thm:integer-price-equilibrium}}

\begin{proof}
At a feasible supply, the set of feasible allocations is
finite and nonempty, so an efficient allocation exists.
Theorem~\ref{thm:second-welfare} supports it with an integer
price vector, proving the claim.
\end{proof}

\section{Proof of Theorem~\ref{thm:necessity}}
We first prove a real-price version of necessity for universal equilibrium existence. Below define $B_u:=\dom(u)$.

\begin{theorem}[Necessity for universal equilibrium existence]\label{thm:necessity-real}
Let $\mathcal U$ be a nonempty class of finite-domain utilities on $\Z^n_+$. Suppose 

(i) $u+c\cdot x\in\mathcal U$ for every $u\in\mathcal U$ and every $c\in\R^n$, with unchanged effective domain; and 

(ii) for every $1\le m\le n$, every $u^1,\ldots,u^m\in\mathcal U$, and every integer supply $q\in \Z^n_+$ for which there are vectors $z^j\in\conv(B^j)$ for all $j\in M$ such that $\sum_{j=1}^m z^j=q$, there exists a competitive equilibrium in the economy $\mathcal M=(u^j,\ j\in M;q)$.

Then there is a single unimodular exchange system $\Omega$ such that every $u\in\mathcal U$ is $\Omega^{\flat}$-discrete concave.
\end{theorem}

\begin{proof}
We use the max-convolution argument of \citet{SunYang2002}.
For $1\le m\le n$ and $u^1,\ldots,u^m\in\mathcal U$, let
$U=\oplus_{j=1}^m u^j$. Since
$\conv(\dom (U))=\sum_j\conv(B_{u^j})$, condition (ii) gives
an equilibrium $(p,(x^j)_j)$ at every
$q\in\conv(\dom (U))\cap\Z^n$. Individual optimality yields
\begin{equation}\label{eq:aggregate-support}
 U(z)-p\cdot z\le\sum_j u^j(x^j)-p\cdot q
 \le U(q)-p\cdot q \qquad(z\in\dom (U)).
\end{equation}
Averaging over any convex combination with mean $q$ proves
discrete concavity of $U$. Hence every demand set of $U$ is
hole free. Taking $m=1$ also gives $C_x\ne\emptyset$
for every $u\in\mathcal U$ and $x\in B_u$.

Set $E=\bigcup_{u\in\mathcal U}E(u)$. For linearly independent
$r^1,\ldots,r^k\in E$, Lemma~\ref{lem:perturb} and (i) give
$v^j\in\mathcal U$ with
$\conv D_{v^j}(0)=[a^j,a^j+L_jr^j]$,
where $a^j\in\Z^n$ and $L_j\in\Z_{++}$.
Since $k\le n$, the aggregate demand set
$D_V(0)=\sum_jD_{v^j}(0)$ is hole free for
$V=\oplus_{j=1}^k v^j$.

Suppose $\sum_j\alpha_jr^j\in\Z^n$. Subtracting integer parts,
assume $0\le\alpha_j<1$. Then
\[
 \sum_j(a^j+\alpha_jr^j)
 \in\conv (D_V(0))\cap\Z^n=D_V(0).
\]
By primitivity, this sum equals $\sum_j(a^j+t_jr^j)$
for integers $t_j$. Independence gives $\alpha_j=t_j$,
proving unimodularity.

If $r,s\in E$ satisfy that for each coordinate $i$, $r_i$ and $s_i$
are either both even or both odd. Then $(r+s)/2\in\Z^n$. By unimodularity, $r$ and $s$ must be linearly dependent,
and primitivity gives $s=\pm r$. 
Thus each pattern of even and odd coordinates occurs for  at most two
members of $E$, and $E$ is finite. Take $\Omega=E$ if
$E\ne\emptyset$ and the signed unit vectors otherwise.

Fix $u\in\mathcal U$ and distinct $x,y\in B_u$ with $x-y=kr$,
where $k\in\Z_{++}$ and $r$ is primitive.
Since $E(u)\subseteq\Omega$, Lemma~\ref{lem:price-separation}
gives $d\in\Omega$ with $p\cdot d\le q\cdot d$ for all
$p\in C_x$ and $q\in C_y$. If $r\in\Omega$, we may take
$d=r$, since $kp\cdot r\le u(x)-u(y)\le kq\cdot r$.
Applying 
Lemma \ref{lem:price-bound} to $(x,d)$ and $(y,-d)$ gives
$x-d,y+d\in B_u$ and
\[
 u(x)-u(x-d)=\max_{p\in C_x}p\cdot d
 \le\min_{q\in C_y}q\cdot d=u(y+d)-u(y).
\]
This proves \eqref{eq:dc} for the same $\Omega$ throughout
$\mathcal U$.
\end{proof}

To prove Theorem \ref{thm:necessity}, we first use equilibrium existence for one agent
and two identical agents to establish that every utility is integer-valued.
Second, integer rescaling yields equilibrium existence for rational linear
perturbations, which extends to all real linear perturbations by density
and closedness, allowing us to apply Theorem~\ref{thm:necessity-real}.

\begin{proof}[Proof of Theorem \ref{thm:necessity}]
\textbf{Step 1. Integer utility values.}
Fix $u\in\mathcal U$. Let $I=\{x\in B_u\mid u(x)\in\mathbb Z\}$ and
suppose $J=B_u\setminus I$ contains some $y$. By (ii), the one-agent
economies $(u;0)$ and $(u;y)$ yield prices $p^0,p^1$ supporting $0$
and $y$, respectively. Since $u(0)=0$, we have $0\in I$. Thus
\[
 f(p)=\max_{x\in I}\{u(x)-p\cdot x\}
      -\max_{z\in J}\{u(z)-p\cdot z\}
\]
satisfies $f(p^0)\ge0\ge f(p^1)$. Both maxima are over finite sets,
so $f$ is continuous. Hence $f(p)=0$ for some $p\in[p^0,p^1]$,
and there exist $x\in I$ and $z\in J$ with $x,z\in D_u(p)$.

Since $n\ge2$, apply (ii) to $(u,u;x+z)$. Let $s$ be an integer
equilibrium price and $(\bar x,\bar z)$ a clearing allocation at $s$.
As $\bar x+\bar z=x+z$, optimality of $x,z$ at $p$ implies
\[
 2V_u(s)=u(\bar x)+u(\bar z)-s\cdot(x+z)
 \le u(x)+u(z)-s\cdot(x+z)\le 2V_u(s).
\]
Equality implies $x,z\in D_u(s)$, so
$u(x)-u(z)=s\cdot(x-z)\in\mathbb Z$, contradicting $x\in I$ and
$z\in J$. Thus $u$ is integer-valued on $B_u$.

\medskip\noindent
\textbf{Step 2. A common exchange system.}
Fix $1\le m\le n$, $u^1,\ldots,u^m\in\mathcal U$ and an admissible
supply $q$. For $a=(a^1,\ldots,a^m)\in\mathbb R^{nm}$, consider
economy
 $\mathcal M(a)=(w_a^1,\ldots,w_a^m;q)$, with $w_a^j(x)=u^j_{1,a^j}(x)$.
If $a$ is rational, choose a common denominator $k>0$ so that
$c^j=ka^j\in\mathbb Z^n$ for every $j$. Define the economy
$\mathcal M_k(a)=(v^1,\ldots,v^m;q)$ with $v^j(x)=u^j_{k,c^j}(x)$. By (i) and (ii), $\mathcal M_k(a)$
admits an equilibrium at some price $s$. Since $v^j=kw_a^j$ for
every $j$, the same allocation clears $\mathcal M(a)$ at $s/k$.

For each feasible allocation $b=(b^j)_j$ in $\mathcal M(a)$ with $b^j\in B_{u^j}$ and $\sum_{j=1}^m b^j=q$, let $A_b$ be the set of
$a$ for which some real price supports $b$ in $\mathcal M(a)$.
This set is the projection onto $a$ of the polyhedron in $(a,p)$ defined by
\[
 (p-a^j)\cdot(z-b^j)\ge u^j(z)-u^j(b^j)
 \qquad (1\le j\le m,\ z\in B_{u^j}).
\]
Thus each $A_b$ is a polyhedron. Since there are finitely many
allocations, $A:=\bigcup_b A_b$ is closed. It contains $\mathbb Q^{nm}$.  Now fix any $a\in\mathbb R^{nm}$. By the density of the rational
numbers in the real numbers, choose a sequence
$a_k\in\mathbb Q^{nm}$ with $a_k\to a$. Then
$ a_k\in A$ and $A$ is closed implies that  $a\in A$. Hence $A=\mathbb R^{nm}$, i.e.,   $\mathcal M(a)$ admits an equilibrium
at a real price.

Thus the class $ \mathcal U_\R=\{u_{1,a}\mid 
 u\in\mathcal U,\ a\in\mathbb R^n\}$ is closed under real linear perturbations and satisfies (ii) with real
prices. Theorem~\ref{thm:necessity-real} gives a single unimodular
exchange system $\Omega$ for which every member of
$\mathcal U_\R\supseteq\mathcal U$ is $\Omega^\flat$-discrete concave.
\end{proof}

\section{Proof of Theorem \ref{thm:second-welfare}}

 \begin{proof}
Fix $q\in\dom(U)\cap \Z_+^n$ and an efficient allocation
$X=(x^1,\ldots,x^m)$ with $\sum_i x^i=q$.
By max-convolution closure, $U=u^1\oplus\cdots\oplus u^m$
is integer-valued and $\Omega^{\flat}$-discrete concave.

Define $g_q:\Z^n\to\Z\cup\{+\infty\}$ by
$ g_q(z)=
 U(q)$ if $z=q$, and  $+\infty$ otherwise. Since $\dom(-g_q)=\{q\}$, the exchange condition for $-g_q$
holds vacuously. Thus $g_q$ is $\Omega^{\flat}$-discrete convex.
The functions $U$ and $g_q$ agree on the intersection of
their effective domains, $\{q\}$.
By Theorem~\ref{thm:separation}, there exist $a\in\Z$
and $p\in\Z^n$ such that
$ U(z)\le a+p\cdot z\le g_q(z)$ for $z\in\Z^n$.
At $z=q$ both inequalities are equalities. Hence
\[
 U(z)-p\cdot z\le a=U(q)-p\cdot q
 \qquad(z\in\Z^n),
\]
so $q\in D_U(p)$.

It remains to show that $p$ supports $X$.
By efficiency, $U(q)=\sum_{j\in M}u^j(x^j)$.
For every agent $j\in M$ and every $y\in\dom(u^j)$,
the definition of aggregate utility gives
\[
 U(q-x^j+y)\ge U(q)-u^j(x^j)+u^j(y).
\]
Since $q\in D_U(p)$, we obtain
\[
 u^j(y)-u^j(x^j)
 \le U(q-x^j+y)-U(q)
 \le p\cdot(y-x^j).
\]
Rearranging yields
$u^j(x^j)-p\cdot x^j\ge u^j(y)-p\cdot y$.
Thus $x^j\in D_{u^j}(p)$ for every $j\in M$, so the integer
price vector $p$ supports $X$.
\end{proof}

\section{Proof of Proposition~\ref{prop:general-quadratic}}

\begin{proof}
Fix distinct $x,y\in B_K(C)$ and write $x-y=k\rho$,
where $k\in\Z_{++}$ and $\rho$ is primitive.
Put $a=Px$ and $b=Py$, so
$a,b\in\{0,\ldots,K\}^r$, $x=Ca$, and $y=Cb$.
For any feasible exchange $d$, direct expansion gives
\[
u(x-d)+u(y+d)-u(x)-u(y)
=d^{\mathsf T}H(x-y)-d^{\mathsf T}Hd.
\]

If $\rho\in\Omega$, take $d=\rho$.
Since $P\rho\in\Z^r$, the vectors
\[
P(x-\rho)=(1-1/k)a+b/k,\qquad
P(y+\rho)=a/k+(1-1/k)b
\]
are integer points of $[0,K]^r$.
Thus $x-\rho,y+\rho\in B_K(C)$, and the displayed
utility difference equals
$(k-1)\rho^{\mathsf T}H\rho\ge0$.

If $\rho\notin\Omega$, choose $j$ with $a_j\ne b_j$,
put $s=\operatorname{sgn}(a_j-b_j)$, and take
$d=sc^j\in\Omega$.
Let $e_j$ be the $j$th standard unit vector in $\Z^r$.
Then $a-se_j$ and $b+se_j$ remain in
$\{0,\ldots,K\}^r$, so the exchange is feasible.
Since $PC=I_r$, its utility gain is $\lambda_j\bigl(|a_j-b_j|-1\bigr)\ge0$. Both cases satisfy Definition~\ref{def:omega-dc}.
\end{proof}

\section{Proof of Proposition~\ref{prop:separable-construction}}
\begin{proof}
For each $h$, define $f_h(tc^h)=\phi_h(t)$ for $t\in \ell_h$
and set $f_h=-\infty$ elsewhere. For $a,b\in \ell_h$ with $a>b$,
nonincreasing marginal increments imply
\[
\phi_h(a)-\phi_h(a-1)
\leq \phi_h(b+1)-\phi_h(b).
\]
This is the exchange inequality for $ac^h$ and $bc^h$ with
the prescribed exchange $d=c^h$. Thus each $f_h$ is
$\Omega^{\flat}$-discrete concave.

Since every $x\in B$ has a unique representation $x=Cq$
with $q=Px$, we have $u(x)=\beta^{\mathsf T}x+
(f_1\oplus\cdots\oplus f_r)(x)$. The result follows from closure under max convolution
and linear perturbations.
\end{proof}

\section{Proof of Lemma \ref{lem:price-separation} and its corollary}

In this final section, we establish three auxiliary lemmas for the somewhat involved proof of Lemma \ref{lem:price-separation}.
Lemma~\ref{lem:graphic} separates price regions for a special set of directions.
Lemma~\ref{lem:geometry} finds such a set. Lemma~\ref{lem:extract} shows
how to keep a chosen change in demand using only directions in that set.
We begin by introducing some mathematical concepts and notation for the reader’s convenience.

\topic{Orthogonal projection}\label{sec:projection}

Pick $e\in \R^n$ and $W\subseteq \R^n$. 
The orthogonal complement of $W$ is $W^\perp=\{v \mid v\cdot w=0\text{ for every }w\in W\}$ and $e^\perp=(\R e)^\perp$. For $e\ne0$, orthogonal projection along $e$ is
\begin{equation}\label{eq:projection}
T_e:\R^n\to e^\perp,\qquad T_e(v)=v-\frac{v\cdot e}{e\cdot e}\,e.
\end{equation}
This uniquely decomposes $v$ into $T_e(v)\in e^\perp$ and a multiple
of $e$. Hence $T_e(e)=0$, $T_e(w)=w$ on $e^\perp$, and
$T_e(T_e(v))=T_e(v)$. Its kernel (vectors sent to zero) is $\R e$,
and its image (attained values) is $e^\perp$. Since the kernel of $T_e$ is $\R e$, we have
$T_e(u)=T_e(v)$ if and only if $u-v\in\R e$.
Moreover, linearity gives
\begin{equation}\label{eq:projectionproperties}
 T_e\Big(\sum_j\theta_jv_j\Big)=\sum_j\theta_jT_e(v_j).
\end{equation}
Thus $T_e$ preserves differences and affine combinations. Write
$T_e(A)=\{T_e(a) \mid a\in A\}$. Suppose now that $W$ is a linear subspace of $\R^n$. Then $T_e$ is injective (distinct points
have distinct images) on $W$ and all its translates exactly when $W\cap\R e=\{0\}$. Under this condition it preserves affine independence and
membership in affine hulls within that space. The $T_e(r_j)$ are
independent exactly when $e,r_1,\ldots,r_k$ are independent. Project
a relation in one direction, or lift a projected relation to a multiple
of $e$ in the other. For example, $T_{(1,0)}(2,3)=(0,3)$ and
$T_{(1,1)}(1,0)=(1/2,-1/2)$. For direction sets only, we omit zero images and never rescale.

\topic{The coefficient property} Let $\E\subseteq\R^n\setminus\{0\}$ be a finite symmetric
set of vectors. Whenever $\E$ is contained in a unimodular
exchange system $\Omega$, it satisfies the following
coefficient property:
\begin{equation*}\tag{U}\label{U}
 r=\sum_{j=1}^k\alpha_jr_j,\quad r,r_j\in\E,\quad r_1,\ldots,r_k
 \text{ independent}\quad\Longrightarrow\quad \alpha_j\in\{-1,0,1\}.
\end{equation*}
Indeed, the coefficients are integers. For $\alpha_i\ne0$, replacing
$r_i$ by $r$ preserves independence. Solving back for $r_i$ makes
$1/\alpha_i$ integral too, so $\alpha_i=\pm1$. This is the Dantzig
property of \citeauthor{Heller1957} (\citeyear{Heller1957}, (1.6)--(1.7)).

\citet[Lemma 4.1]{Heller1957} shows that this property survives projection
along the span of members of the set. For $e\in\E$, $\overline{\E}=T_e(\E)\setminus\{0\}$
is finite and symmetric. If $T_e(r)=\sum_j\alpha_jT_e(r_j)\in\overline{\E}$
with the $T_e(r_j)$ independent, \eqref{eq:projectionproperties} gives
$r-\sum_j\alpha_jr_j=be$ for some real $b$.
Since $e,r_1,\ldots,r_k$ are independent, applying \eqref{U} to
$r=be+\sum_j\alpha_jr_j$ proves the claim. This argument needs only
\eqref{U}, so it works repeatedly, even with noninteger coordinates.

\topic{Cells and gradients}
A function $F$ is convex if $F((1-t)p+tq)\le(1-t)F(p)+tF(q)$
for all $0\le t\le1$. An affine function $b+g\cdot p$ has gradient
$g$, the vector of its first partial derivatives. A piecewise affine
function is affine on each of finitely many polyhedra covering its domain.
An affine minorant is an affine function bounded above by $F$ everywhere.
Consider a finite maximum of distinct affine functions,
\[
 F(p)=\max_{1\le j\le N}\ell_j(p),\qquad \ell_j(p)=b_j+g_j\cdot p.
\]
This maximum is continuous and convex. Call the closed equality
region $P_j=\{p\mid F(p)=\ell_j(p)\}$ a \emph{cell} only if its interior is
nonempty. For a cell $P=P_j$, define
\begin{equation}\label{eq:cellgradient}
g_P=g_j=\nabla F(p)\qquad(p\in\intr (P)).
\end{equation}
This gradient belongs to the affine piece. No boundary derivative is required. For example, $\max\{0,2-t\}$ has gradients $-1,0$ on
the interiors of $(-\infty,2]$, $[2,\infty)$ and no derivative at $2$.
Distinct cells have distinct gradients, since among parallel pieces only
the higher one can win and identical pieces have been merged. For
$F=V_u$, a full-dimensional $C_z$ has $V_u(p)=u(z)-p\cdot z$ and
$g_{C_z}=-z$. We handle supporting sets with empty interior separately. For $F=V_u$, our cells correspond to the $n$-cells of the
price complex in \citet[Definition 2.5 and Lemma 2.9]{BaldwinKlemperer2019}.

Away from the hyperplanes where pieces with different gradients tie,
a unique maximizer persists locally. Such prices are dense (every open ball meets
them), so the finitely many closed cells cover $\R^n$. Each cell is
the intersection of its facet half-spaces. Delete redundant inequalities,
those implied by the rest. For each remaining inequality join an interior
point to a point violating just that inequality. At equality all others
are still strict, giving a relatively open part of a facet.

\topic{General position}
Let $\HH$ consist of the finitely many distinct hyperplanes containing
cell facets. Write $H=\{p \mid e_H\cdot p=t_H\}$, choosing a normal
$e_H\in\E$ whenever the hypothesis on normals is imposed.
A point on $H$ is generic if it belongs to no other member of $\HH$.
A generic segment, or one in general position, has endpoints off all these
hyperplanes and meets only one at a time. Such segments are dense. Fix a first endpoint $a$ outside
all hyperplanes in $\HH$. If $[a,b]$ meets two distinct
hyperplanes $H_1,H_2$ at the same point, then $b$ lies in
the affine hull of $\{a\}\cup(H_1\cap H_2)$, which has
dimension at most $n-1$. Thus choosing $b$ requires
avoiding only finitely many proper affine subspaces,
whose union has empty interior. The same argument applies
within any affine space using the distinct proper
hyperplanes induced there.

\begin{figure}[htbp]
\centering
\begin{tikzpicture}[PS diagram]
  \coordinate (a)  at (-4.5,-1.8);
  \coordinate (b)  at ( 4.5, 1.8);
  \coordinate (bp) at ( 4.5,  .6);
  \draw[PS line] (0,-2.15) -- (0,2.15) node[above] {$H_1$};
  \draw[PS line] (-5.2,0) -- (5.2,0) node[right] {$H_2$};
  \draw[PS dashed] (a) -- (b);
  \draw[PS solid]  (a) -- (bp);
  \draw[PS line,-{Latex[length=5pt]},shorten <=5pt,shorten >=5pt]
     (b) -- (bp);
  \fill[black] (a) circle (2.2pt) node[below left] {$a$};
  \fill[black] (b) circle (2.2pt) node[right] {$b$};
  \fill[black] (bp) circle (2.2pt) node[right] {$b'$};
  \draw[black,fill=white,line width=1pt] (0,0) circle (2.6pt)
      node[above left=2pt] {$o$};
  \fill[black] (0,-.6) circle (2.4pt) node[below right=1pt] {$p$};
  \fill[black] (2.25,0) circle (2.4pt) node[below right=1pt] {$q$};
\end{tikzpicture}
\caption{A generic segment obtained by moving one endpoint.}
\label{fig:price-general-position}
\par\smallskip
\begin{minipage}{.97\linewidth}
The dashed segment $[a,b]$ meets both hyperplanes at $o$. Moving $b$ to $b'$ gives a generic segment that crosses $H_1$ at $p$ and $H_2$ at $q$.
\end{minipage}
\end{figure}
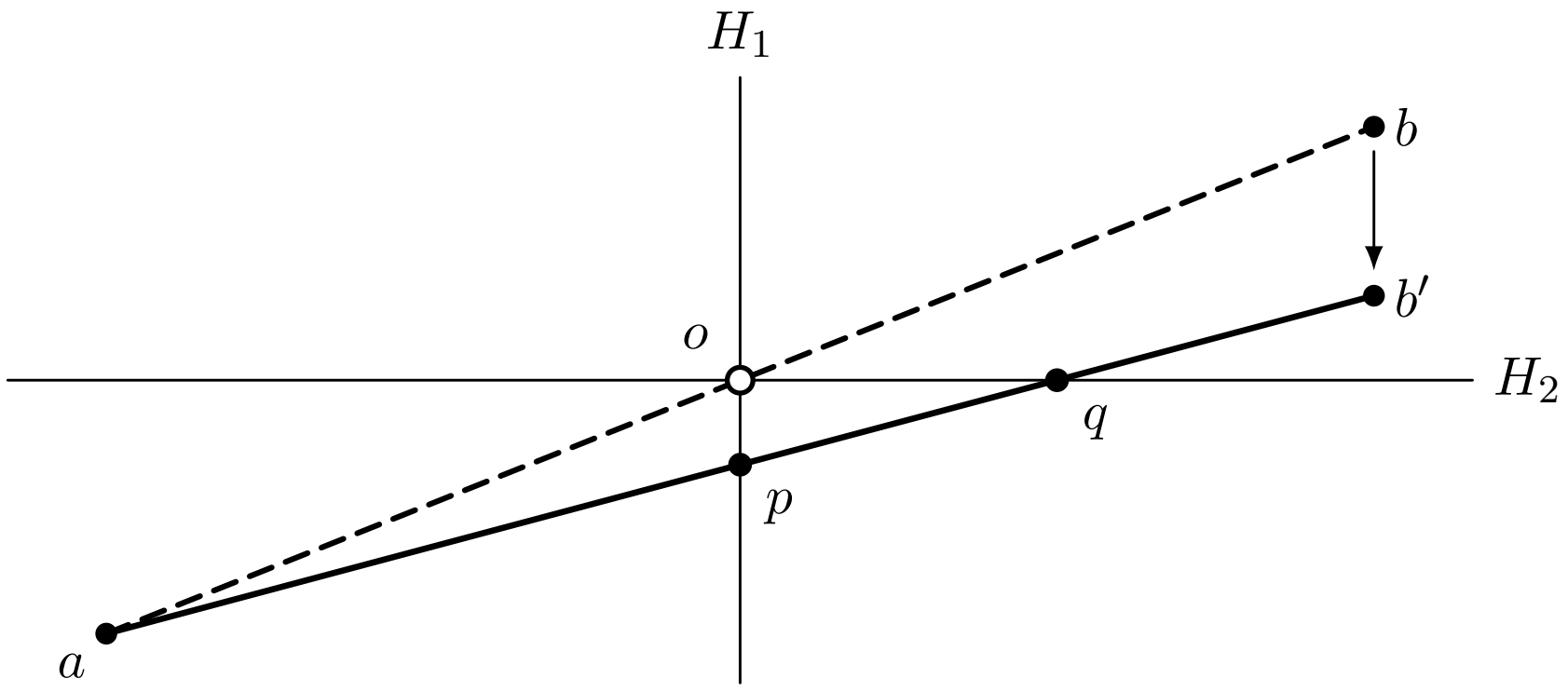%

\topic{Crossings and facet weights}
The strict side inequalities of $\HH$ divide its complement into open
convex regions. Each lies in a single cell. A segment \emph{crosses} $H$
when it passes from one open side to the other. At a generic $p\in H$,
write $g^+$ and $g^-$ for the gradients just above and below the
threshold $e_H\cdot p=t_H$. Continuity makes the two pieces agree locally
on $H$, so their gradient difference is perpendicular to $H$. Define
the \emph{facet weight} $m_H(p)=m_H^F(p)$ by
\begin{equation}\label{weight}
                       g^+-g^-=m_H(p)e_H .
\end{equation}
It is locally constant at generic points of $H$ and zero inside a cell.
For $F=V_u$ and a primitive integer normal $e_H$, the
positive weight $m_H(p)$ coincides with the facet weight $w_u(F)$ of the locus of indifference prices (LIP) at the
facet $F$ crossed at $p$ in \citet[Definition 2.3 and Proposition 2.4]{BaldwinKlemperer2019}. 

\begin{figure}[htbp]
\centering
\begin{tikzpicture}[PS diagram,x=1.48cm,y=1.00cm]
  \draw[black,line width=.75pt] (-1.75,-1.75) -- (0,0) -- (3.55,0);
  \draw[black,line width=1.45pt] (0,0) -- (0,1.75)
     node[above] {$H=\{p\mid p_1=0\}$};
  \draw[black,line width=.7pt,dash pattern=on 3.5pt off 2.8pt] (0,0) -- (0,-1.75);
  \fill[black] (0,0) circle (1.75pt);
  \node at (-2.08,1.00) {$g^-=(-2,0)$};
  \node at ( 2.10,1.20) {$g^+=(0,0)$};
  \node at ( 2.10,-.68) {$g=(0,-2)$};
  \draw[PS solid,-{Latex[length=6pt]}] (-.62,1) -- (.62,1);
  \draw[PS solid,-{Latex[length=6pt]}] (-.62,-1) -- (.62,-1);
  \fill[black] (0,1) circle (2.35pt) node[above left=1pt] {$p$};
  \draw[black,fill=white,line width=.95pt] (0,-1) circle (2.35pt) node[above left=1pt] {$\bar p$};
  \node at (2.10,.61) {$m_H(p)=2$};
  \node at (2.10,-1.27) {$m_H(\bar p)=0$};
\end{tikzpicture}
\caption{Two crossings of the same facet hyperplane.}
\label{fig:price-facet-weights}
\par\smallskip
\begin{minipage}{.97\linewidth}
Let $F(p)=\max\{0,-2p_1,-2p_2\}$ and $e_H=(1,0)$. At $p=(0,1)$,
the upper arrow crosses a facet and demand changes from $(2,0)$ to
$(0,0)$. At $\bar p=(0,-1)$, the lower arrow stays in one cell and
demand remains $(0,2)$. Thus $m_H(p)=2$ and $m_H(\bar p)=0$.
\end{minipage}
\end{figure}
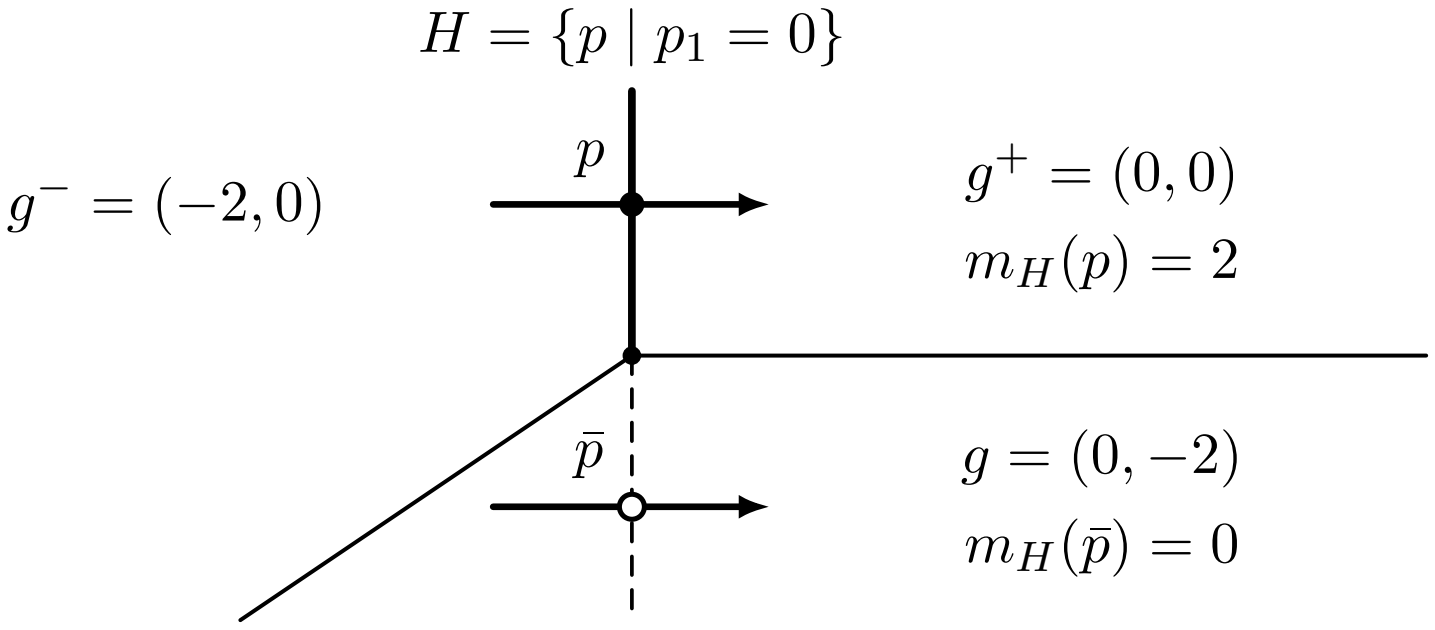%

For any continuous function being affine on these regions, convexity is equivalent
to nonnegative weights. On a generic segment of direction $w$, the change
in slope at a crossing is $m_H(p)|e_H\cdot w|$ in either order. Convexity
requires this to be nonnegative. Conversely, nonnegative weights give
nondecreasing slopes, hence convexity on generic segments, and continuity
extends the inequality to all segments.

\topic{Compatibility at an intersection}
Suppose only two hyperplanes occur locally, with independent normals
$e,f$. Denote the weight across the first by $m_\pm$ according to the side
of the second, and across the second by $n_\pm$ according to the side of
the first. Going from the $(-,-)$ region to $(+,+)$ in either order
gives the same total gradient change,
\[
                 m_-e+n_+f=n_-f+m_+e.
\]
Independence implies $m_-=m_+$ and $n_-=n_+$. Thus crossing one
hyperplane leaves the weight across the other unchanged.

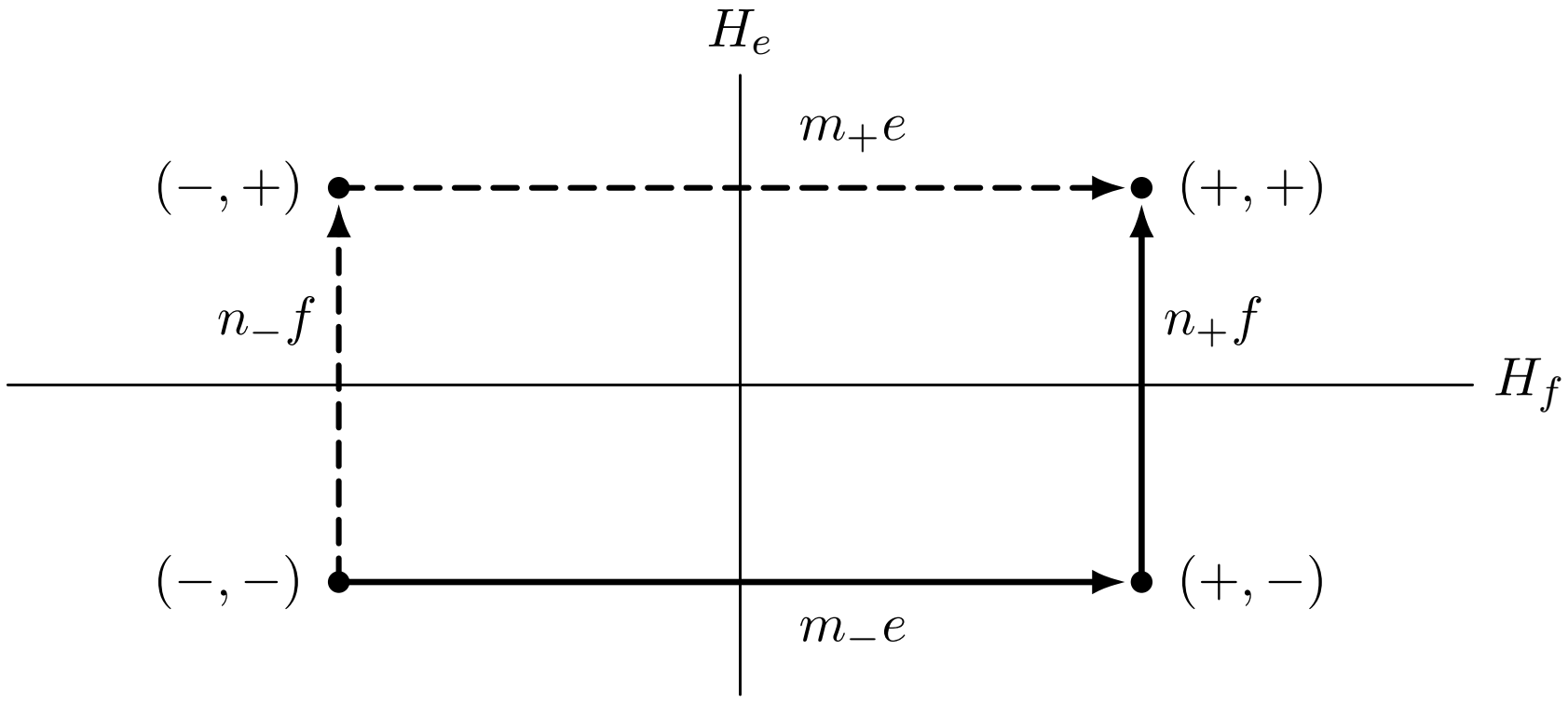
\begin{figure}[htbp]
\centering
\begin{tikzpicture}[PS diagram]
  \coordinate (mm) at (-2.85,-1.40);
  \coordinate (pm) at ( 2.85,-1.40);
  \coordinate (mp) at (-2.85, 1.40);
  \coordinate (pp) at ( 2.85, 1.40);
  \draw[PS line] (0,-2.20) -- (0,2.20) node[above] {$H_e$};
  \draw[PS line] (-5.2,0) -- (5.2,0) node[right] {$H_f$};
  \draw[PS solid,PS arrow] (mm) -- (pm);
  \draw[PS solid,PS arrow] (pm) -- (pp);
  \draw[PS dashed,PS arrow] (mm) -- (mp);
  \draw[PS dashed,PS arrow] (mp) -- (pp);
  \node at ( .80,-1.78) {$m_-e$};
  \node at (3.36, .45) {$n_+f$};
  \node at (-3.36,.45) {$n_-f$};
  \node at (.80,1.78)  {$m_+e$};
  \fill[black] (mm) circle (2.2pt) node[left=3pt] {$(-,-)$};
  \fill[black] (pm) circle (2.2pt) node[right=3pt] {$(+,-)$};
  \fill[black] (mp) circle (2.2pt) node[left=3pt] {$(-,+)$};
  \fill[black] (pp) circle (2.2pt) node[right=3pt] {$(+,+)$};
\end{tikzpicture}
\caption{Crossing two hyperplanes in opposite orders.}
\label{fig:price-compatibility}
\par\smallskip
\begin{minipage}{.97\linewidth}
The solid path crosses $H_e$ below the intersection and the dashed path
crosses it above. Both paths join the same two cells, so they give the
same total change in gradient. Since $e$ and $f$ are independent, the
weights agree on each hyperplane, giving $m_-=m_+$ and $n_-=n_+$.
\end{minipage}
\end{figure}%

\subsection{Lemma~\ref{lem:graphic}. Separation for difference directions}\label{sec:lemma1}

Suppose each facet normal can be chosen as the difference of
two points from a common affinely independent list
$a_1,\ldots,a_m$. Each facet inequality then takes the form
$p\cdot a_i\le p\cdot a_j+c$ for some constant $c$.
We show that if no direction in $\E$ separates two distinct
cells, we can choose one price in each cell such that the
slope of $F$ must decrease at some facet crossing along the
segment joining these prices, contradicting convexity.

\begin{lemma}\label{lem:graphic}
Let $F$ be a finite maximum of affine functions and $\E$ a symmetric
set of nonzero vectors. Suppose $a_1,\ldots,a_m$ are affinely independent
and each cell facet has a normal in $\E\cap\{a_i-a_j\mid i\ne j\}$.
For any distinct cells $P,Q$, some $d\in\E$ separates them, meaning
$p\cdot d\le q\cdot d$ for all $p\in P,q\in Q$.
\end{lemma}

\begin{proof}
Join interior points of $P,Q$ by a generic segment. Each gradient change
is a multiple of a difference $a_k-a_l$. Adding them gives
\[
            g_Q-g_P=\sum_{k=1}^m\beta_k a_k,\qquad \sum_k\beta_k=0.
\]
By affine independence the coefficients do not depend on the path.
As $g_P\ne g_Q$, fix $i$ with $\beta_i>0$. Set $d_j=a_i-a_j$
and $\mathcal J_i=\{j\ne i\mid d_j\in\E\}$, nonempty since some change
contributes to $\beta_i$.

Use the price coordinates $\pi(p)=(\pi_1(p),\ldots,\pi_m(p))$ given by
$\pi_k(p)=(a_k-a_i)\cdot p$, so $\pi_i(p)=0$ and $\pi_j(p)=-d_j\cdot p$. All other coordinates can be prescribed
freely because the $a_k-a_i$, $k\ne i$, are independent. Each facet
inequality takes the form $\pi_k\le\pi_l+c$ for a constant $c$.
If $v,w$ satisfy it, then
$\min\{v_k,w_k\}\le\min\{v_l,w_l\}+c$, and likewise for maxima.
Taking the smaller entry in each coordinate, or the larger in each,
preserves every inequality and the fixed zero entry. Each resulting
vector is realized in the same cell.

If every $d_j$ fails to separate, choose $p^j\in P,q^j\in Q$ witnessing
the failure for $j\in\mathcal J_i$. Taking the coordinatewise minimum
in $P$ and maximum in $Q$ gives $p\in P,q\in Q$ with
\[
 \pi_j(p)\le\pi_j(p^j)<\pi_j(q^j)\le\pi_j(q) \qquad(j\in\mathcal J_i).
\]
Perturb the endpoints into the interiors and into general position,
preserving strictness. Thus $w=q-p$ satisfies $d_j\cdot w<0$ for
all $j\in\mathcal J_i$. Each nonzero change involving $i$ is
$\lambda d_j$ for such a $j$. Convexity gives a strict slope increase
$\lambda d_j\cdot w>0$, so $\lambda<0$. These changes contribute
negatively to $\beta_i$ and all others contribute zero, contradicting
$\beta_i>0$.
\end{proof}

For our purposes, consider the case where $F=V_u$ and
$\E=E(u)$. The cells $P$ and $Q$ then correspond to
full-dimensional price cells $C_x$ and $C_y$, and
$d\in E(u)$ is a possible direction of demand change.

\subsection{Lemma~\ref{lem:geometry}. The geometry of admissible directions}\label{sec:lemma2}

The proof of Lemma~\ref{lem:geometry} consists of three parts.
Part 1 identifies independent price coordinates on a hyperplane.
Part 2 finds a subspace $L$ where the directions have the form required
by Lemma~\ref{lem:graphic}. Part 3 restricts interactions between directions
inside and outside $L$, which is the key to Lemma~\ref{lem:extract}.

\begin{lemma}\label{lem:geometry}
Let $\E\subset\R^n\setminus\{0\}$ be finite, symmetric and satisfy \eqref{U}.
\begin{enumerate}
\setlength{\itemsep}{2pt}\setlength{\parskip}{0pt}
\item Fix $e\in\E$. In each plane (two-dimensional linear subspace)
containing $e$ and at least three lines from $\E$, one can choose a
\emph{partner} $s_i$ with
\[
 \E\cap\spn_\R(\{e,s_i\})=\pm\{e,s_i,s_i-e\}.
\]
With one choice per plane, $e,s_1,\ldots,s_k$ are independent
($k=0$ if there are no such planes).
\item Start with $a_1=0,a_2=e,a_3=s$, where $e,s$ are independent and
$e,s,s-e\in\E$. Add any point outside the current affine hull whose
differences from at least three distinct earlier points belong to $\E$.
After each step the list is affinely independent and, for
$L=\spn_\R(\{a_1,\ldots,a_m\})$,
\[
              \E\cap L\ \subseteq\ \{a_i-a_j\mid 1\le i,j\le m,i\ne j\}.
\]
Stop when no addition is possible, after at most $n+1$ points in total.
Call such a list maximal and $L$ its span. The inclusion need not be equality.
\item For any such maximal list, take \emph{any} independent $e,s$ with
$e,s,s-e\in\E\cap L$. If $r\notin L$ and $r,r-e\in\E$, then exactly
five direction lines occur in their three-dimensional span,
\begin{equation}\label{five}
       \E\cap\spn_\R(\{e,s,r\})=\pm\{e,s,s-e,r,r-e\}.
\end{equation}
\end{enumerate}
\end{lemma}

\topic{Connection with Heller}
For sets satisfying \eqref{U} in dimension $k$,
\citet[Theorem 4.2]{Heller1957} bounds the number of direction lines
by $k(k+1)/2$. At equality, \citet[Theorem 4.6]{Heller1957} identifies the
symmetric set as all differences of distinct vertices of a $k$-dimensional simplex. Part 2 gives the representation needed here even if some
differences are missing.

\begin{proof}
\emph{Part 1.} By \eqref{U}, each line has at most one pair of opposite
vectors in $\E$. Given independent $e,t\in\E$, the only further lines
in their plane are those of $t-e$ and $t+e$. Both cannot occur, since
$t=\tfrac12(t-e)+\tfrac12(t+e)$ would violate \eqref{U}. Reversing
$t$ if necessary gives $s_i,s_i-e$.

Under $T_e$, $s_i$ and $s_i-e$ have the same image. The independence of the projected vectors follows from
\citet[proof of Theorem~4.2]{Heller1957}. We give a direct verification for completeness.
Suppose a smallest dependent sublist of $T_e(s_i)$ has indices
$1,\ldots,h$. Distinct planes give nonparallel images, so $h\ge3$.
Express the last image through the others. By minimality and projected
\eqref{U}, all coefficients are $1$ or $-1$. Lifting gives
$\sum_{i=1}^h\varepsilon_i s_i=be$, $\varepsilon_i\in\{-1,1\}$.
For any subset $A$ of these indices replace $s_i$ by $s_i-e$ on $A$.
The images are unchanged, so $e$ and the first $h-1$ modified vectors
are independent. Solving for the last vector and applying \eqref{U} gives
\[
                    \left|b-\sum_{i\in A}\varepsilon_i\right|\le1.
\]
Taking $A$ first as the positive and then as the negative indices gives
two numbers in $[-1,1]$ differing by $h\ge3$, a contradiction.
Independence of the images gives the asserted independence with $e$.

\emph{Part 2.} Each addition preserves affine independence, giving the
stated size bound. We prove the inclusion by induction on the list length
for every symmetric set satisfying \eqref{U}. This allows us to
apply the induction after projection. Part 1 covers the initial triangle.
Suppose $a_m$ was added last. For $r\in\E\cap L$ write uniquely
\[
                   r=\sum_{j=1}^m\alpha_j a_j,\qquad\sum_j\alpha_j=0.
\]
This is possible since $a_1=0$. If $\alpha_m=0$, apply induction.
Otherwise choose three earlier indices $T$ with $v_t=a_m-a_t\in\E$
for $t\in T$, and put $W=\spn_\R(\{a_1,\ldots,a_{m-1}\})$.

For each $t\in T$, use $T_{v_t}$ from \eqref{eq:projection}.
Since $a_m\notin W$ and $a_t\in W$, $W\cap\R v_t=\{0\}$.
The projection is injective on $W$. Thus the earlier points stay
affinely independent, each earlier addition stays outside the preceding
affine hull and all required differences survive. The projected set
satisfies \eqref{U}. As $T_{v_t}(a_m)=T_{v_t}(a_t)$, induction on the
earlier projected list makes $T_{v_t}(r)$ zero or a difference of
two earlier projected points. Its coefficients are given by
\[
 T_{v_t}(r)=(\alpha_t+\alpha_m)T_{v_t}(a_t)
             +\sum_{\substack{j<m\\j\ne t}}\alpha_jT_{v_t}(a_j).
\]
They sum to zero. By uniqueness they are all zero or consist of one
$1$, one $-1$ and zeros. If some $\alpha_t=0$, the combined coefficient
is $\alpha_m\ne0$. Moving it back to index $m$ gives the required
difference for $r$. Otherwise all three $\alpha_t$ are nonzero.
For each projection the other two already occupy both nonzero positions.
Hence $\alpha_t+\alpha_m=0$ for every $t\in T$ and $\alpha_j=0$ off
$T\cup\{m\}$. The original coefficients sum to $-2\alpha_m\ne0$,
a contradiction.

\emph{Part 3.} By Part 2, $e,s,s-e$ are differences of listed points.
If $e=a_i-a_j$ and $s=a_k-a_l$, uniqueness forces
$i=k$ or $j=l$. Otherwise $s-e$ would have two positive terms and two
negative ones with no cancellation. Translating the common endpoint to zero and, if necessary,
negating the list puts $0,e,s$ on it. Both operations preserve $L$
and the stopping rule.

Up to sign, \eqref{U} writes any direction in the indicated span outside
$\spn_\R(\{e,s\})$ as $r+\alpha e+\beta s$. Apply \eqref{U} in the four bases
\[
          (e,s,r),\quad(e,s,r-e),\quad(e,s-e,r),\quad(e,s-e,r-e).
\]
The coefficients of $e$ are $\alpha,\alpha+1,\alpha+\beta,\alpha+\beta+1$.
Thus $\alpha,\alpha+\beta\in\{-1,0\}$, leaving
$r,r-e,r-s,r-e+s$. If $r-s\in\E$, we could add $r$ using $0,e,s$.
If $r-e+s\in\E$, we could add $e-r$ using the same points. Both
violate maximality. Part 1 covers the remaining plane.
\end{proof}

For our purposes, let $\E=E(u)$ and take $e=e_H$, where
$H$ is a facet hyperplane of $V$. A partner $s_i$ of
$e_H$ is a direction of demand change linearly independent
of $e_H$ such that $s_i-e_H$ is also a direction of
demand change.

\subsection{Lemma~\ref{lem:extract}. Extracting a positive facet weight}\label{sec:lemma3}

A generic segment joining interior points of distinct cells
$P$ and $Q$ of $F$ may cross a facet whose hyperplane $H^*$
fails to separate them. We construct a convex function $G$
that retains a positive weight at the crossing point $p^*$,
is affine on every cell of $F$ and uses only directions in
one span from Lemma~\ref{lem:geometry}. We can then apply
Lemma~\ref{lem:graphic} to the distinct cells of $G$ containing
$P$ and $Q$, respectively, to separate $P$ and $Q$.

\begin{lemma}\label{lem:extract}
Let $\E$ be as in Lemma~\ref{lem:geometry} and $F$ a finite maximum
of affine functions with cell facet normals in $\E$. Fix the facet
hyperplanes $\HH$ and their normals $e_H$ as in \eqref{weight}.
Suppose $p^*,\bar p$ are generic points of the same $H^*\in\HH$ and
$m_{H^*}^F(p^*)>0=m_{H^*}^F(\bar p)$. There exist a maximal list
$a_1,\ldots,a_m$ from Lemma~\ref{lem:geometry}(2), its span $L$
containing $e_{H^*}$, and a convex function $G$, itself a finite maximum
of affine functions, with the following properties.
\begin{enumerate}
\setlength{\itemsep}{2pt}\setlength{\parskip}{0pt}
\item $G$ is affine on every cell of $F$. Each such cell is
contained in a cell of $G$.
\item Every facet of $G$ lies in some $H\in\HH$ with
$e_H\in\E\cap L$, so its normal can be chosen as $a_i-a_j$.
\item Using the same normals, at every generic $p\in H\in\HH$,
\[
        0\le m_H^G(p)\le m_H^F(p),\qquad m_{H^*}^G(p^*)>0 .
\]
In particular $m_H^G(p)=0$ whenever $e_H\notin L$.
\end{enumerate}
\end{lemma}

\begin{proof}
Write $m_H=m_H^F$ throughout the proof.
\medskip

\noindent\textbf{Step 1. Describe the weight by intervals.}
Fix $H\in\HH$ and put $e=e_H$. For the partners $s_i$ in
Lemma~\ref{lem:geometry}(1), use $z_i=s_i\cdot p$ on $H$. A hyperplane
with normal parallel to $s_i$ or $s_i-e$ fixes one value of $z_i$
there, since $e\cdot p=t_H$. Remove all such values arising from $\HH$
from each coordinate line. An interval choice $U=(U_1,\ldots,U_k)$
selects one of the remaining open intervals for each $z_i$.
Every choice describes a nonempty relatively open convex region in $H$
given by $z_i\in U_i$, since $e,s_1,\ldots,s_k$ are independent.

The weight is constant at the generic points of this region. To join
two such points, choose an intermediate point in the region so that both
segments are generic within $H$. 
Apply the general position argument within $H$ to the
distinct proper hyperplanes induced by $\HH$. The finitely
many exceptional affine subspaces for both endpoints
cannot cover this relatively open region. If two other
hyperplanes meet $H$ in the same nonempty hyperplane of $H$, their
normals and $e$ lie on three distinct lines in a plane. Part 1 of
Lemma~\ref{lem:geometry} puts that intersection at a removed value.
Thus each permitted crossing involves just two hyperplanes, and
compatibility preserves the weight. Write $m_H(U)$ for this common value.

\medskip
\noindent\textbf{Step 2. Separate the interval choices inside and outside $L$.}
Take any maximal list from Lemma~\ref{lem:geometry}(2) whose span $L$
contains $e$. Arrange the weights in a finite table $m_H(I,J)$, with
\[
       I=(U_i)_{s_i\in L}\quad\text{indexing rows},\qquad
       J=(U_i)_{s_i\notin L}\quad\text{indexing columns}.
\]
If $s_1\in L$ and $s_2\notin L$ are the only partners, then
$I=(U_1)$ and $J=(U_2)$. An empty group has just one choice, the
empty tuple. In two dimensions, a starting triangle spans $\R^2$,
so $J$ is empty and the table has one column.
Subtract the smallest entry in each column from every entry in that column,
\begin{equation}\label{rho}
            \rho_H(I,J)=m_H(I,J)-\min_{I'}m_H(I',J).
\end{equation}
We claim that the resulting entry depends only on the row $I$.

Compare adjacent intervals in one row coordinate $s\in L$ and one
column coordinate $r\notin L$, holding all others fixed. If either
group admits no change, the claim is immediate. Choose $p_0\in H$ at
both shared endpoints, with the other coordinates strictly inside their
intervals. Independence permits this choice. Within the affine space
specified by the three equalities, avoid all hyperplanes of $\HH$ that
do not contain that space. Introduce the local coordinates
\[
         c=e\cdot(p-p_0),\quad a=s\cdot(p-p_0),\quad b=r\cdot(p-p_0).
\]
The affine space defined by $c=a=b=0$ is precisely
$p_0+\spn_\R(\{e,s,r\})^\perp$. Extend $e,s,r$ to a basis, using the remaining scalar products with
$p-p_0$ as coordinates fixed at zero. By the choice of $p_0$, every member of
$\HH$ through it contains the affine space given by $c=a=b=0$.
Its normal therefore lies in $\spn_\R(\{e,s,r\})$. By \eqref{five} the
only possible hyperplanes through $p_0$ are
\[
                c=0,\qquad a=0,\qquad a=c,\qquad b=0,\qquad b=c.
\]
 
Choose $\delta>0$ small enough to avoid all other hyperplanes and to
keep all other interval choices fixed. Take $0<\varepsilon<\delta$.
On each slice $c=\pm\varepsilon$ look at the four corners
$a=\pm\delta,b=\pm\delta$.
Let $g_{\sigma\tau}(c)$ be the gradient there, with signs referring to
$a,b$, respectively. On each slice the lines are vertical or horizontal.
At each intersection just two hyperplanes occur. By compatibility, moving
from left to right crosses the same hyperplanes with the same weights at the top and bottom, so
\[
              g_{++}(c)-g_{-+}(c)=g_{+-}(c)-g_{--}(c).
\]
Subtract the identity at $-\varepsilon$ from that at $+\varepsilon$.
At each corner only $c=0$ is crossed. Denoting its weight there by
$m_{\sigma\tau}$, \eqref{weight} gives, after cancelling $e$,
\[
                        m_{++}-m_{-+}=m_{+-}-m_{--}.
\]
Thus the change between adjacent rows is the same in adjacent columns.
Summing along successive interval changes makes
$m_H(I,J)-m_H(I',J)$ independent of $J$ for any $I,I'$.
Maximizing over $I'$ proves the claim by \eqref{rho}. Write the result
as $\rho_H(I)$. Nonnegativity of the original weights gives
\begin{equation}\label{domination}
                    0\le\rho_H(I)\le m_H(I,J)\qquad\text{for all }I,J.
\end{equation}

\noindent\textbf{Step 3. Choose $L$ to keep the weight at $p^*$.}
Let $U^*$ be the tuple at $p^*$ on $H^*$. Among all tuples of zero
weight, choose $U^0$ differing from $U^*$ in the fewest coordinates.
Such a tuple exists by the assumption at $\bar p$. Pick one differing
coordinate with partner $s_i$. Start with $0,e_{H^*},s_i$, extend to a
maximal list and use its span $L$.

Write $U^*=(I^*,J^*)$ and $U^0=(I^0,J^0)$. Since $s_i\in L$,
$(I^*,J^0)$ differs from $U^*$ in strictly fewer coordinates than
$U^0$ does. Its weight must be positive. Column $J^0$ has minimum zero
at $I^0$. By Step 2 the retained weight is the same in column $J^*$,
\[
         \rho_{H^*}(I^*,J^*)=\rho_{H^*}(I^*,J^0)=m_{H^*}(I^*,J^0)>0.
\]

\noindent\textbf{Step 4. Construct $G$ from the retained weights}
This step is related to \citet[Theorem 2.14(1)]{BaldwinKlemperer2019}. In their setting
of price facets with integer normals and positive integer weights, a
valuation exists precisely when the weights are \emph{balanced};
see \citet[Definition 2.13]{BaldwinKlemperer2019}. On a small loop around each face of dimension
$n-2$, orient each primitive normal toward the side entered at the crossing.
The weighted normals must sum to zero. Here weights may be real.
We construct $G$ directly by translating $F$.

Put $\HH_L=\{H\in\HH\mid e_H\in L\}$. Choose $v\in L^\perp$ such that
$v\cdot r\ne0$ for all $r\in\E\setminus L$. Each excluded subspace
is proper in $L^\perp$ since $r\notin L$. If there are no exclusions
take $v=0$. With $F(p)=\max_j(b_j+g_j\cdot p)$, set
\[
        M=\max_j g_j\cdot v,\qquad
        W(p)=\max_{j: g_j\cdot v=M}(b_j+g_j\cdot p).
\]
On any bounded set $W(p)=F(p+\lambda v)-\lambda M$ for all sufficiently
large $\lambda$. Every omitted term loses $\lambda(M-g_j\cdot v)$,
which eventually exceeds any initial advantage on that set.

Translation fixes the hyperplanes in $\HH_L$ and eventually moves
every other one away from any given bounded set. So $W$ has boundaries
only in $\HH_L$. On $H\in\HH_L$, the coordinates in $I$ stay fixed,
and each outside coordinate eventually enters a fixed unbounded interval.
Write $J_H^\infty$ for this latter tuple. Thus the weight of $W$ is
$m_H(I,J_H^\infty)$. Set
\[
 c_H=\min_{I'}m_H(I',J_H^\infty),\qquad
 G(p)=W(p)-\sum_{H\in\HH_L}c_H\max\{e_H\cdot p-t_H,0\}.
\]
Up to an affine function, $G$ is the residual term in the
polyhedral split decomposition of $W$
\citep[Theorem~2.2 and (2.21)]{Hirai2006}.
This decomposition does not require unimodularity. The maximum in each summand has weight one on its own hyperplane and zero
elsewhere. Hence $G$ has weight $\rho_H(I)$ on $H\in\HH_L$ and
zero on the remaining hyperplanes. By \eqref{domination} all weights are
nonnegative, so $G$ is convex. Each of its finitely many affine pieces
is a global minorant. Indeed, starting inside the piece and moving toward
any point, convexity prevents the slope from falling. By continuity these pieces cover all prices, so $G$ is their maximum.

Inside each cell of $F$, \eqref{domination}  implies that all
weights of $G$ are zero. Generic segments there give a single gradient, and continuity
extends the affine expression to the whole cell. This puts it in a cell
of $G$. Lemma~\ref{lem:geometry}(2) represents every retained normal as
a difference of listed points. Step 3 gives $m_{H^*}^G(p^*)=\rho_{H^*}(I^*)>0$.
\end{proof}

For our purposes, consider the case where $F=V_u$ and
$\E=E(u)$. The points $p^*$ and $\bar p$ on the same
facet hyperplane $H^*$ correspond to crossings with and
without a change in demand, respectively.

\subsection{Completing the proof}\label{sec:finish}

\begin{proof}[Proof of Lemma \ref{lem:price-separation}] Set $\E=E(u)$. Since $E(u)\subseteq\Omega$,
$\E$ satisfies \eqref{U}.

A bundle may be demanded only at prices where the buyer is indifferent.
We first place $C_x,C_y$ in distinct full-dimensional cells of $V$.
\citet[Lemmas 2.8 and 2.9]{BaldwinKlemperer2019} explain how a region of ties is the
intersection of the full-dimensional price regions containing it.

Suppose $S\subseteq C_z$ is nonempty and convex, $p\in\relint (S)$ and
$w\in D_u(p)$. Then $S\subseteq C_w$. Indeed, the payoff difference
$u(z)-q\cdot z-u(w)+q\cdot w$ is affine in $q$, nonnegative on $S$
and zero at $p$. If positive at $q\in S$, it would be negative at
$p+\varepsilon(p-q)\in S$ for small $\varepsilon>0$, a contradiction.

For each $z=x,y$ take $p\in\relint (C_z)$. Choose $h$ with distinct
$h\cdot w$ for distinct tied bundles, avoiding finitely many hyperplanes.
Because $B$ is finite, no bundle outside $D_u(p)$ can become optimal
under a sufficiently small price change.
For small $\varepsilon>0$, $p+\varepsilon h$ and $p-\varepsilon h$ uniquely select the
minimizer and maximizer of $h\cdot w$ on $D_u(p)$. Each choice persists
on an open ball and its cell contains $C_z$ by the preceding argument.
A tie therefore offers two distinct cells to choose from. If both demands
are singletons the cells are $C_x,C_y$ themselves, with gradients
$-x\ne-y$. In either case choose distinct cells $P,Q$ with
$C_x\subseteq P$ and $C_y\subseteq Q$.

At a relative interior point of a cell facet of $V$, at least two bundles
are demanded, since a unique choice persists locally. Every demanded
bundle ties throughout the facet by the argument for $S$. Their
differences are all perpendicular to it. The demand polytope is therefore
a nondegenerate segment whose primitive direction lies in $\E$. This
proves the needed direction of \citet[Proposition 2.20]{BaldwinKlemperer2019}.

Join interior points of $P,Q$ by a generic segment. Their gradients
differ, so some crossing $p^*$ of a hyperplane $H^*$ has positive facet weight. Suppose first that the weight is positive at every generic
point of $H^*$. If $H^*$ met the interior of some cell, then by density,
their intersection would contain a generic point of $H^*$
with zero weight, a contradiction. Thus $H^*$ misses every
cell interior. Since the segment crosses $H^*$, the two cells lie on opposite closed sides and one of $\pm e_{H^*}$ separates them.

Suppose instead that there exists a generic point
$\bar p\in H^*$ with $m_{H^*}^V(\bar p)=0$. Since
$m_{H^*}^V(p^*)>0=m_{H^*}^V(\bar p)$, we can apply Lemma~\ref{lem:extract} with $F=V_u$ and
$\E=E(u)$. There exists a convex function $G$ being affine on $P,Q$ with positive weight at $p^*$. The cells of $G$
containing $P,Q$ are distinct. A common convex cell would make $G$
affine along the whole segment, excluding the positive weight. Lemma~\ref{lem:graphic}
now separates these cells. In either case we have $d\in\E$ with
\[
            p\cdot d\le q\cdot d\qquad(p\in C_x,\ q\in C_y).
\]

Fixing one price in each set bounds the left side above and the right
side below. To show $I_x=\{p\cdot d\mid p\in C_x\}$ is closed, add
$t=p\cdot d$ as two weak inequalities to the system for $C_x$.
Eliminate one price coordinate at a time. Keep constraints omitting it
and compare every lower bound on it with every upper bound. These
comparisons are necessary and sufficient for a value to exist. If one
type of bound is absent, a sufficiently large or small value works.
This leaves finitely many weak linear inequalities in $t$ describing
exactly $I_x$, so it is closed. The same holds for $I_y=\{q\cdot d\mid q\in C_y\}$. These
nonempty intervals contain their respective finite upper and lower
endpoints. Choosing any $\alpha$ between them proves the lemma.
\end{proof}

It remains to prove Corollary~\ref{cor:integer}.

\begin{proof}
By Lemma~\ref{lem:price-separation}, there exist $d\in E(u)$
and $\beta\in\R$ such that
$p\cdot d\le\beta\le q\cdot d$
 for all $p\in C_x, q\in C_y$. Hole-freeness of $\dom(u)$ and concave extensibility imply
discrete concavity of $u$. Hence every demand set is hole free
by Lemma~\ref{lem:demand-cells}(ii).
Since $d\in E(u)\subseteq\Omega$ and $p\cdot d$ is bounded
above on $C_x$, Lemma~\ref{lem:price-bound} gives
$x-d\in\dom(u)$ and
$ \alpha:=\max_{p\in C_x}p\cdot d
 =u(x)-u(x-d)\in\Z$. As $\alpha\le\beta$, the required inequalities follow.
\end{proof}

\end{document}